\documentclass[fleqn,usenatbib]{mnras}

\usepackage{newtxtext,newtxmath}
\usepackage{subcaption}
\usepackage[T1]{fontenc}
\usepackage{xcolor}

\DeclareRobustCommand{\VAN}[3]{#2}
\let\VANthebibliography\thebibliography
\def\thebibliography{\DeclareRobustCommand{\VAN}[3]{##3}\VANthebibliography}

\usepackage{graphicx}	
\usepackage{amsmath}	
\usepackage{orcidlink}
\usepackage{anyfontsize}
\usepackage{multirow}
\usepackage{pdflscape}  

\newcommand{\afflink}[1]{\hyperlink{aff:#1}{\textsuperscript{#1}}}

\title[To be or not to be a Planet]{To be or not to be a Planet: multi-wavelength verification of deep desert Neptunes}

\author[I. S. Lockley et al.]{Isobel S. Lockley$^{\orcidlink{0009-0003-0928-3588}}$,\afflink{1}$^,$\afflink{2}\thanks{E-mail: isobel.lockley@warwick.ac.uk}
David J. Armstrong$^{\orcidlink{0000-0002-5080-4117}}$,\afflink{1}$^,$\afflink{2}
Kaiming Cui$^{\orcidlink{0000-0003-1535-5587}}$,\afflink{1}$^,$\afflink{2}
Karen A.\ Collins$^{\orcidlink{0000-0001-6588-9574}}$,\afflink{3}
\newauthor
Andreas Hadjigeorghiou$^{\orcidlink{0000-0003-2222-8746}}$,\afflink{1}$^,$\afflink{2}
Yoshi N. E. Eschen$^{\orcidlink{0009-0006-6397-2503}}$,\afflink{1}$^,$\afflink{2}$^,$\afflink{4}
Morgan A. Mitchell$^{\orcidlink{0009-0004-6130-7775}}$,\afflink{1}$^,$\afflink{2}
Colin Littlefield$^{\orcidlink{0000-0001-7746-5795}}$,\afflink{5}$^,$\afflink{6}
\newauthor
Robert J. S. Airey$^{\orcidlink{0000-0001-8461-5659}}$,\afflink{1}$^,$\afflink{7}
Ioannis Apergis$^{\orcidlink{0009-0004-7473-4573}}$,\afflink{1}$^,$\afflink{2}$^,$\afflink{7}
Khalid Barkaoui$^{\orcidlink{0000-0003-1464-9276}}$,\afflink{8}$^,$\afflink{9}$^,$\afflink{10}
James A. Blake$^{\orcidlink{0000-0002-5903-2387}}$,\afflink{1}$^,$\afflink{7}
Sarah Deveny,\afflink{5}$^,$\afflink{6}
\newauthor
Akihiko Fukui$^{\orcidlink{0000-0002-4909-5763}}$,\afflink{8}$^,$\afflink{11}
Steve B. Howell,\afflink{5}
Ismael Mireles$^{\orcidlink{0000-0002-4510-2268}}$,\afflink{12}
Norio Narita$^{\orcidlink{0000-0001-8511-2981}}$,\afflink{8}$^,$\afflink{11}$^,$\afflink{13}
Richard P. Schwarz$^{\orcidlink{0000-0001-8227-1020}}$,\afflink{3}
\newauthor
Avi Shporer,\afflink{14}
Gregor Srdoc,\afflink{15}
Keivan G. Stassun$^{\orcidlink{0000-0002-3481-9052}}$,\afflink{16}
Carl Ziegler$^{\orcidlink{0000-0002-0619-7639}}$,\afflink{17}
\\\\
\hypertarget{aff:1}$^{1}$Department of Physics, University of Warwick, Gibbet Hill Road, Coventry CV4 7AL, UK\\
\hypertarget{aff:2}$^{2}$Centre for Exoplanets and Habitability, University of Warwick, Gibbet Hill Road, Coventry CV4 7AL, UK\\
\hypertarget{aff:3}$^{3}$Center for Astrophysics \textbar \ Harvard \& Smithsonian, 60 Garden Street, Cambridge, MA 02138, USA\\
\hypertarget{aff:4}$^{4}$Isaac Newton Group of Telescopes, Apartado de correos 321, 38700, Santa Cruz de La Palma, Spain\\
\hypertarget{aff:5}$^{5}$NASA Ames Research Center, Moffett Field, CA 94035, USA\\
\hypertarget{aff:6}$^{6}$Bay Area Environmental Research Institute, Moffett Field, CA 94035, USA\\
\hypertarget{aff:7}$^{7}$Centre for Space Domain Awareness, University of Warwick, Gibbet Hill Road, Coventry CV4 7AL, UK\\
\hypertarget{aff:8}$^{8}$Instituto de Astrof\'isica de Canarias (IAC), Calle V\'ia L\'actea s/n, 38200, La Laguna, Tenerife, Spain\\
\hypertarget{aff:9}$^{9}$Astrobiology Research Unit, Universit\'e de Li\`ege, 19C All\'ee du 6 Ao\^ut, 4000 Li\`ege, Belgium\\
\hypertarget{aff:10}$^{10}$Department of Earth, Atmospheric and Planetary Science, Massachusetts Institute of Technology, 77 Massachusetts\\
\hypertarget{aff:11}$^{11}$Komaba Institute for Science, The University of Tokyo, 3-8-1 Komaba, Meguro, Tokyo 153-8902, Japan \\
\hypertarget{aff:12}$^{12}$Department of Physics and Astronomy, The University of New Mexico, 210 Yale Blvd NE, Albuquerque, NM 87106, USA\\
\hypertarget{aff:13}$^{13}$Astrobiology Center, 2-21-1 Osawa, Mitaka, Tokyo 181-8588, Japan\\
\hypertarget{aff:14}$^{14}$Kavli Institute for Astrophysics and Space Research, Massachusetts Institute of Technology, 02139 Cambridge, MA, USA\\
\hypertarget{aff:15}$^{15}$Kotizarovci Observatory, Sarsoni 90, 51216 Viskovo, Croatia\\
\hypertarget{aff:16}$^{16}$Department of Physics and Astronomy, Vanderbilt University, VU
Station 1807, Nashville, TN 37235, USA\\
\hypertarget{aff:17}$^{17}$Department of Physics, Engineering and Astronomy, Stephen F. Austin State University, 1936 North St, Nacogdoches, TX 75962, USA
}

\date{Accepted 2026 December 04. Received 2026 November 23; in original form 2026 August 19}

\pubyear{2015}

\begin{document}
\label{firstpage}
\pagerange{\pageref{firstpage}--\pageref{lastpage}}
\maketitle

\begin{abstract}
We present the analysis of ten \textit{TESS} objects-of-interest (TOIs) residing within the radius-period parameter space known as the `Neptunian desert'. Planet candidates in the Neptunian desert are highly susceptible to hierarchical triple system (HTS) false positives. HTSs have a compact inner binary and a more distant outer tertiary star. They particularly affect the Neptunian desert as the inner binaries often have periods in the same range as the desert, and contamination from the outer tertiary makes the binary eclipses shallow enough to resemble a planetary transit. HTSs present as flat lines in radial velocity measurements, as the long-period tertiary star typically dominates the light, and hence are a difficult form of false positive in large transit surveys such as the Transiting Exoplanet Survey Satellite (\textit{TESS}). We performed simultaneous multi-wavelength observations of a sample of Neptunian desert TOIs with MuSCAT3 and 4 to assess the chromaticity of their transits and validate the best candidates for radial velocity follow-up. Combining this with \textit{TESS} photometry, we validate TOI-3255\,b as a planet and identify the nature of the other TOIs. We perform a joint fit of the validated planet to constrain its planetary parameters. We find a high fraction of the remaining false positives to be chromatic blended eclipses and confirm two to be HTSs. We use two vetting pipelines, \textsc{triceratops+} and \textsc{RAVEN}, to further corroborate our findings. We compare the efficacy of the two vetting pipelines and discuss how our findings should impact follow-up strategies for Neptunian desert planet candidates. 
\end{abstract}

\begin{keywords}
planets and satellites: detection -- techniques: photometric -- techniques: high angular resolution -- planets and satellites:
individual: TOI-3255 (TIC 83395136) 
\end{keywords}



\section{Introduction}

The Neptunian desert is an area of period-radius parameter space where significantly fewer exoplanets have been discovered. The under-density was first identified by \citet{Szabo2011}; the boundaries of the so-called desert were defined by \citet{Mazeh2016} and later refined by \citet{CastroGonzalez2024:neptunian-desert}. The lack of planets cannot be explained by observational biases but is explained by theories of photoevaporation and high-eccentricity migration coupled with tidal disruption \citep{Owen2018, Hallatt2025, Hallatt_2026b, Doyle2025, Bourrier2025}. 

Since the launch of the Transiting Exoplanet Survey Satellite \textit{TESS} \citep{Ricker2015}, the number of exoplanet candidates has increased dramatically, including nearly 800 residing in the Neptunian desert. Recent initiatives, such as large programs on the High Accuracy Radial velocity Planet Searcher (HARPS) (HARPS-NCORES: 1102.C-0249; \citet{NCORES} and HARPS-NOMADS: 1108.C-0697, PI: Armstrong) and the HOt NEptune Initiative (HONEI; \citet{HONEI1, HONEI2}), have confirmed several of these exoplanets by performing radial velocity follow-up observations, for example LTT-9779\,b \citep{Jenkins2020}, NGTS-4\,b \citep{West2019}, TOI-849\,b \citep{Armstrong2020}, TOI-1117\,b \citep{Lockley25}, and a detailed population of Neptune desert planets has been built \citep{Doyle2025}.

However, the number of false positives found among the newly identified TESS objects-of-interest (TOIs) is disproportionately high for the Neptunian desert compared to the total for all TOIs. We calculate $\sim38\%$ of TOIs in the desert being confirmed false positives whilst only $\sim16\%$ of all TOIs (excluding previously known exoplanets) are confirmed false positives, using values from the \textit{TESS} Follow-up Observing Program Working Group Sub Group 1 database \citep{TFOPSG1}. These false positives are made up of confirmed brown dwarfs, photometrically- and spectroscopically-confirmed eclipsing binaries (EBs), off-target nearby eclipsing binaries (NEBs), off-target nearby planet candidates (NPCs) and blended eclipsing binaries (BEBs or HTSs) confirmed by chromaticity. 

We hypothesise that the elevated false-positive rate in the Neptunian desert may be due in part to the misidentification of unresolved hierarchical triple systems. Hierarchical triple systems are made up of a compact short-period EB with a typically more massive long-period tertiary companion. The tertiary companion significantly contaminates the observed light, making eclipses appear shallower, causing underestimations in the size of companions. Furthermore, the periods of the compact inner binaries range from 0.1--10 days \citep{Czavalinga2023}, which precisely corresponds to the period range relevant to the Neptunian desert. Moreover, the inner binary components are likely equal-mass \citep{He2023}, so depth differences between the primary and secondary eclipses may be difficult to detect, meaning that the candidate could be identified at half the true orbital period. In radial velocity observations, flux from the typically larger, brighter, tertiary companion dominates the light, diluting the signal of the EB from radial velocity measurements and instead presenting a flat line, unless the observations span a baseline comparable to the outer companion's orbit, which can be difficult to achieve \citep{Moharana2024}.

It is important to validate planet candidates in the Neptunian desert before radial velocity efforts are wasted on hierarchical triple systems showing flat lines. Several studies have shown simultaneous high-precision, multi-wavelength photometry to be a viable method for validating planets and distinguishing them from hierarchical triple systems \citep{Pelaez-Torres, Parviainen, K2-399}. Planetary transits will display the same depth and shape in different wavelengths, whilst diluted stellar eclipses will change depth depending on the spectral type difference between the stellar companions. For compact hierarchical triple systems, the outer tertiary is typically more blue than the inner binary so the binary eclipse is more diluted and appears shallower in blue wavelengths than red. For this purpose, we took simultaneous multi-wavelength photometric observations of a sample of TOIs in the Neptunian desert. 

Descriptions of the sample selection and observations are in Sections~\ref{sec:Observations} \&~\ref{sec:speck}. We performed exoplanet fits to the data to characterise the individual systems. The method of each fit is described in Section~\ref{sec:Analysis}. We then ran the light curves from TESS and the new multi-wavelength observations through two validation pipelines; \textsc{raven} \citep{hadjigeorghiou2025ravenrankingvalidationexoplanets} and \textsc{Triceratops+} \citep{barrientos2025validationtessplanetcandidates}. The methods and results of the validation pipelines are in Section~\ref{sec:Vetting}. The observational and pipeline results for each individual system are described in Section~\ref{sec:Results}. We discuss the implications of our results and explore the best TESS follow-up methods for the future in Section~\ref{sec:Discussion}.

\section{Photometric Observations}
\label{sec:Observations}

\subsection{Sample Selection}

\begin{figure}
    \centering
    \includegraphics[width=\linewidth]{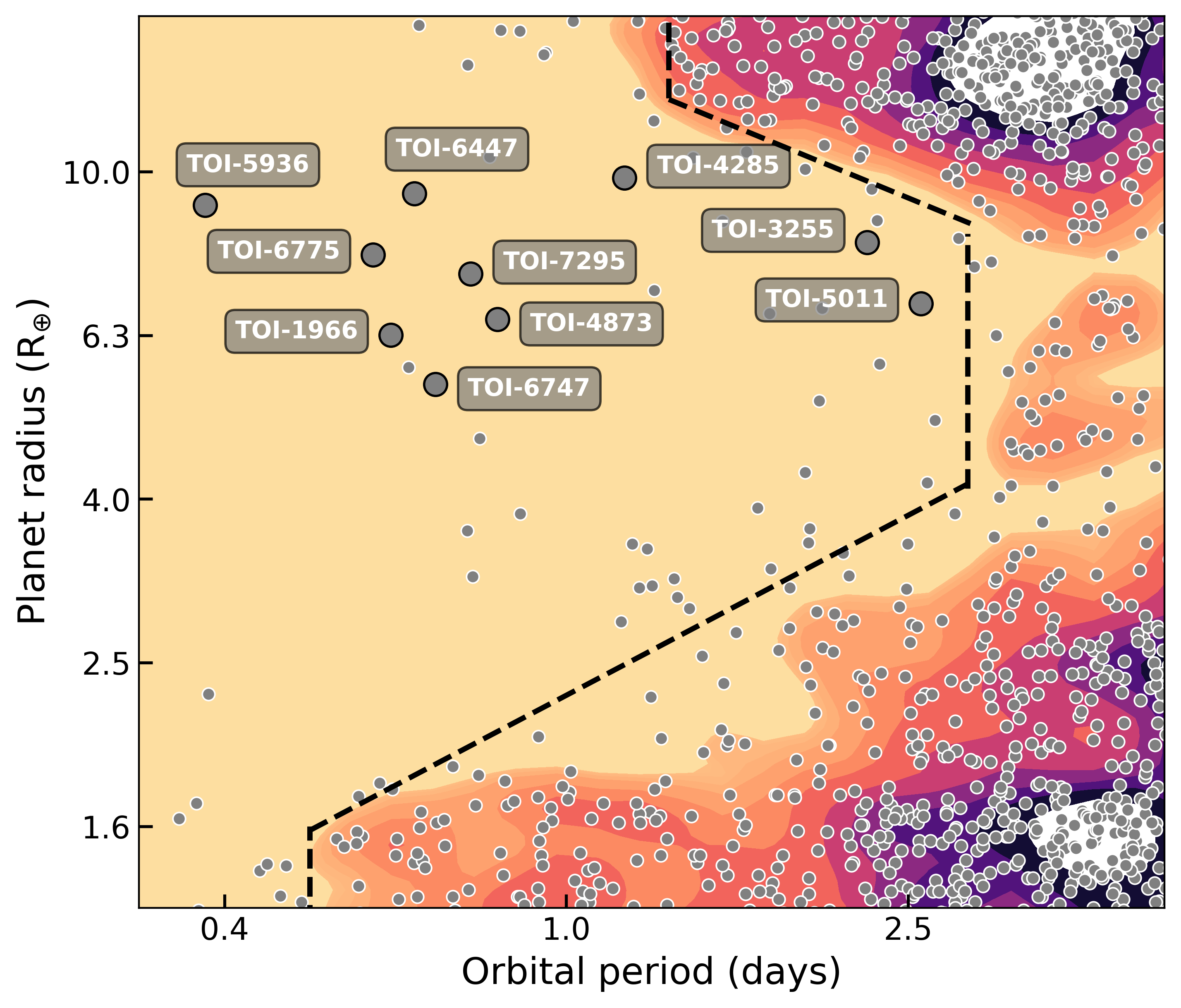}
    \caption{Radius-period plot for all known exoplanets, zoomed in to show the location of our sample targets in the Neptunian desert. The black dashed line indicates the boundaries of the desert with the desert being to the left \citep{CastroGonzalez2024:neptunian-desert}. The grey points and contours show the distribution of exoplanets. The larger labelled points show where the targets in our sample lie in the desert.}
    \label{fig:ND}
\end{figure}

Our sample was selected from TOIs listed as planet candidates (PC) in the NASA Exoplanet Archive (\url{https://exoplanetarchive.ipac.caltech.edu}) \citep{Christiansen_2025}. We excluded targets which already have ongoing investigations, either photometric follow-up or spectroscopic campaigns. We limited our sample to be within the Neptunian desert, using the linearised boundaries defined by \citet{CastroGonzalez2024:neptunian-desert} shown in Figure~\ref{fig:ND}. We further constrain the desert with a period restriction at $P<2.5$\,days and radius restriction from $2R_\oplus$ to $10R_\oplus$. We were granted a program from LCO to observe these targets with the Multicolor Simultaneous Cameras for studying Atmospheres of Transiting exoplanets, MuSCAT3 and MuSCAT4 (PI: I. S. Lockley, ID:LCO2025A-013, joined with PI: A. Shporer, ID:KEY2023B-005). The final observed sample was then randomly selected from those with observable sky coordinates for the MuSCAT instruments. While it was not a requirement, we note that none of the targets show a Non-Single Star (NSS) flag in \textit{Gaia} Data Release 3 (DR3) and only one has a Renormalized Unit Weight Error (RUWE) number greater than 1.4 (Table~\ref{tab:RUWE}).

\subsection{TESS Photometry}

\begin{figure*}
\centering
    \includegraphics[width=\textwidth]{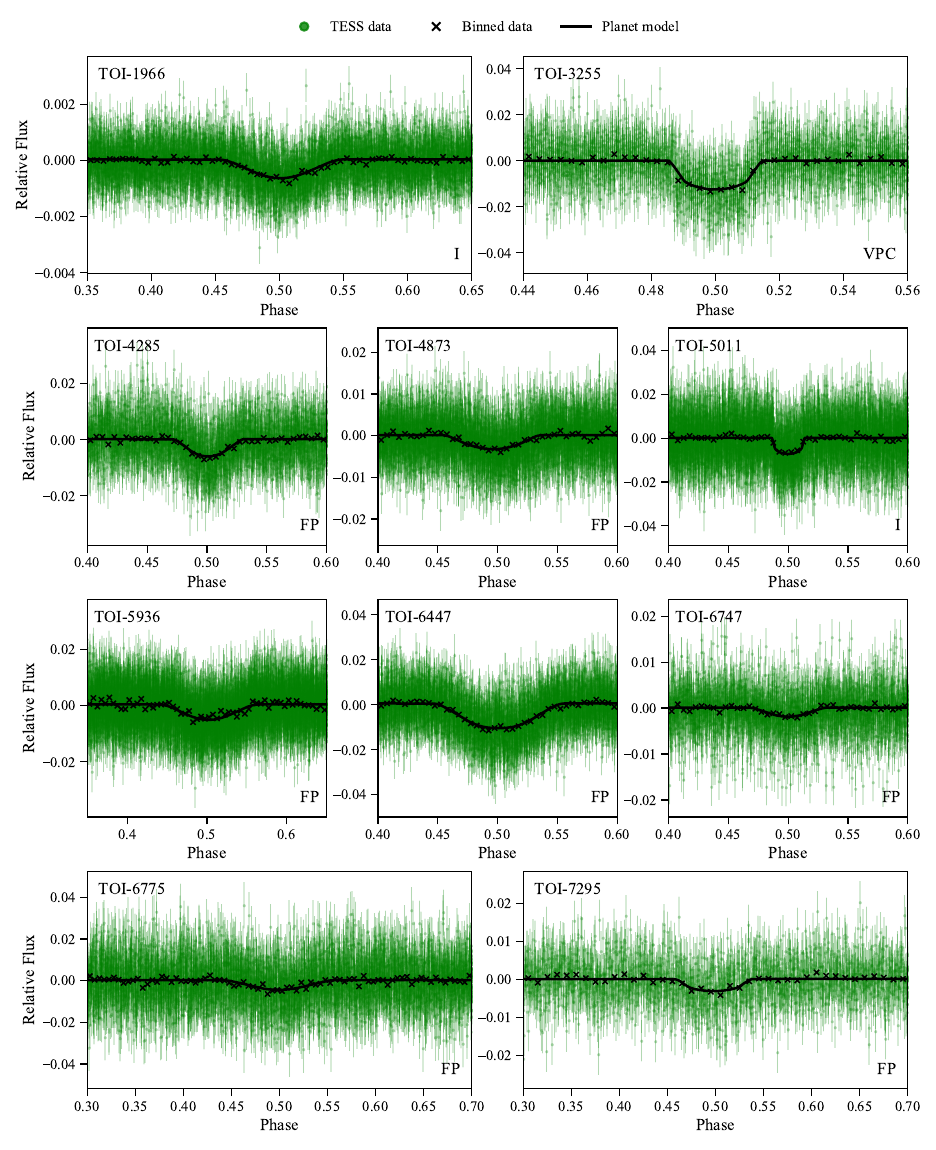}
\caption{Phasefolded light curves from TESS for each target in our sample. The black lines show the best fitting models generated with \textsc{exoplanet}. The lower right corner of each subplot has the resulting observational disposition from this study; FP is False Positive, VPC, is Validated Planet Candidate, and I is Inconclusive. All FPs are likely to be hierarchical triple systems as discussed in Section~\ref{sec:HTS}.}
\label{fig:TESS}
\end{figure*}

All of our targets are TOIs with TESS observations publicly available from the Mikulski Archive for Space Telescopes (MAST\footnote{\url{https://archive.stsci.edu/missions-and-data/transiting-exoplanet-survey-satellite-tess}}). They were assigned TOIs following the identification of transit-like signals by the MIT Quick-Look Pipeline \citep[QLP;][]{Huang_2020, 2021RNAAS...5..234K, 2022RNAAS...6..236K}. Later observations were then processed by the \textit{TESS} Science Processing Operations Center \citep[SPOC;][]{2016SPIE.9913E..3EJ, TESSSPOC2020}, which is located at NASA Ames Research Center. The SPOC pipeline uses the Pre-search Data Conditioning Simple Aperture Photometry \citep[PDCSAP;][]{Smith2012,Stumpe2012,Stumpe2014} to remove artificial trends generated by the instrument. We normalised the light curves and clipped the data using a median-absolute deviation test. Figure~\ref{fig:TESS} shows the phasefolded light curves. Figure~\ref{fig:tpf} shows the TESS target pixel files. Although it was not a requirement for our sample, we note that none of the targets show red flags in their TESS Data Validation Reports (dvr), which are accessible from MAST. 

\subsection{LCOGT: MuSCAT3 \& 4 Multi-Wavelength Photometry}

\begin{figure*}
\centering
\includegraphics[width=\textwidth]{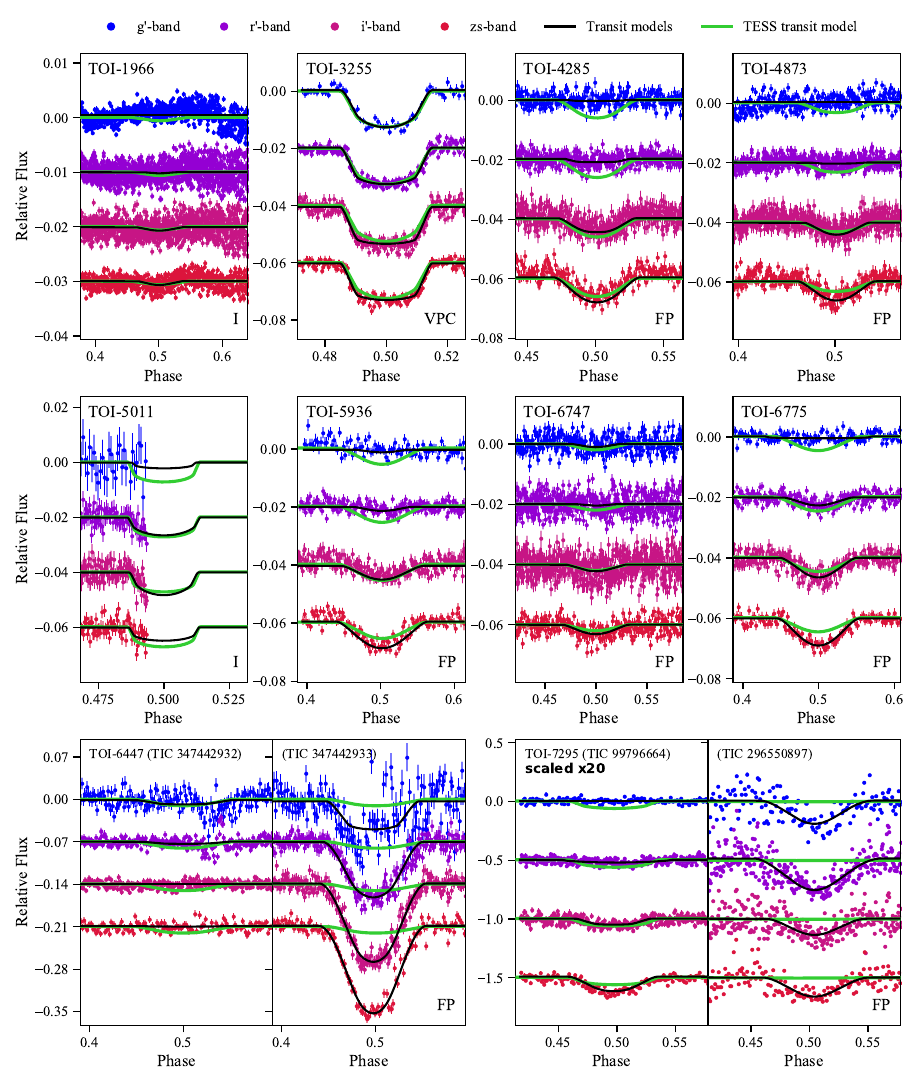}
\caption{Light curves from the ground-based MuSCAT3 or MuSCAT4 instruments, which observe in four (SDSS) wavebands, $g'$ (blue), $r'$ (purple), $i'$ (pink), $zs$ (red). The best fitting models of a planetary transit, generated with \textsc{exoplanet}, for each waveband is plotted as a black line and the best fitting planetary models from the TESS data (Figure~\ref{fig:TESS}) are plotted as a green line. The light curves are shifted to lower relative fluxes for visual comparison. The lower right corner of each subplot has the resulting observational disposition from this study; FP is False Positive, VPC, is Validated Planet Candidate, and I is Inconclusive. All FPs are likely to be hierarchical triple systems as discussed in Section~\ref{sec:HTS}. TOI-6447 and TOI-7295 have two plots each to show the ground-based light curves with apertures around the target (left) and a nearby target (right). The plotted \textit{TESS} models are the same for the target and nearby target.}
\label{fig:planets}
\end{figure*}

\begin{figure*}
\centering
\includegraphics[width=\textwidth]{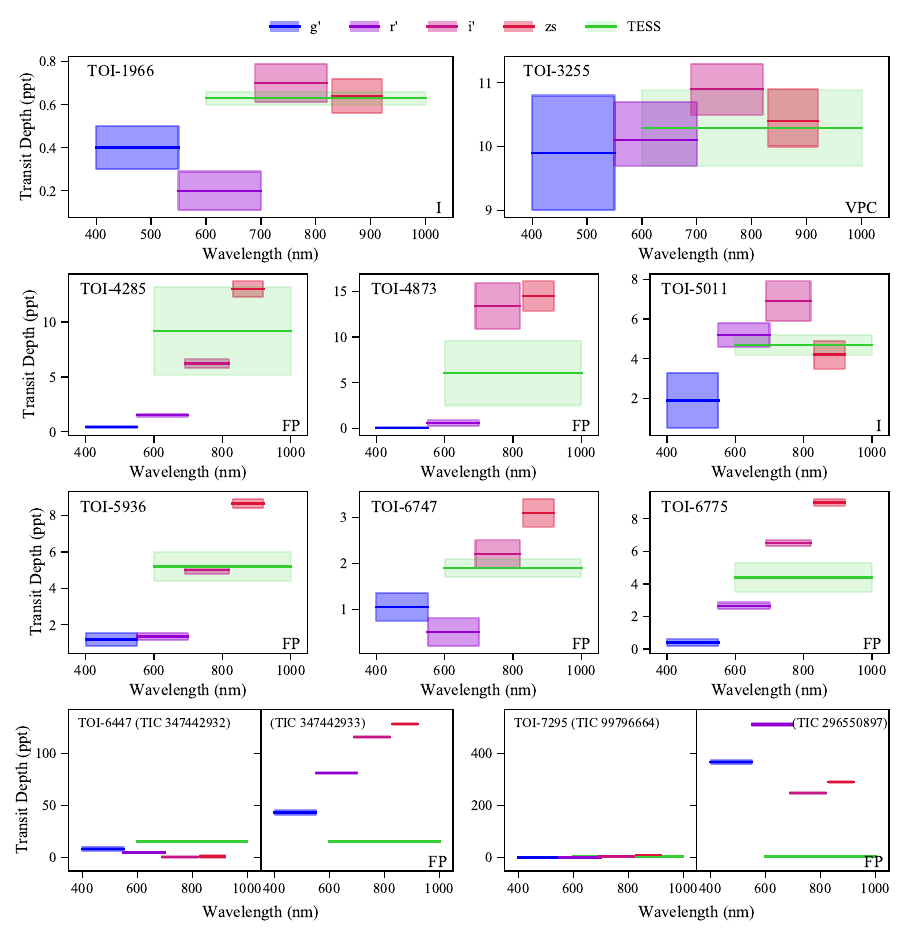}
\caption{Visualisation of the difference in event depth between wavebands. The width of the boxes represent the wavelength ranges of the waveband and height represents the $68\%$ confidence interval. The lower right corner of each subplot has the resulting observational disposition from this study; FP is False Positive, VPC, is Validated Planet Candidate, and I is Inconclusive. All FPs are likely to be hierarchical triple systems as discussed in Section~\ref{sec:HTS}.}
\label{fig:box}
\end{figure*}

We observed full transits of all our targets, except TOI-5011\,b, for which we observed a partial ingress, from the Las Cumbres Observatory Global Telescope \citep[LCOGT;][]{Brown:2013} 2-m network during the 2025A semester (February--August 2025). The 2-m network comprises two telescopes: the Faulkes Telescope North (FTN), located at Haleakala Observatory in Hawaii, and the Faulkes Telescope South (FTS), at Siding Spring Observatory in Australia. Both facilities are equipped with Multicolor Simultaneous Camera for studying Atmospheres of Transiting exoplanets \citep[MUSCAT;][]{MuSCAT3} imagers. MuSCAT3 is installed on the FTN, and MuSCAT4 on the FTS; both instruments are four-channel imagers capable of simultaneous observations in the Sloan Digital Sky Survey (SDSS) $g'$ (400-550nm), $r'$ (550-700nm), $i'$ (700-850nm), and $z_s$ (820-920nm) bands, with fields of view of approximately $9.1\arcmin \times 9.1\arcmin$. The data were extracted and detrended using \textsc{AstroImageJ} \citep{Collins:2017}. The detrended light curves can be seen in Figure~\ref{fig:planets} and the depth differences are presented in Table~\ref{tab:summary} and visualised in Figure~\ref{fig:box}. 

A search of nearby stars was done by \textsc{AstroImageJ} during the data extraction and the apparent transit was found to be off-target for TOI-6447 and TOI-7295. The transit was found to be on contaminating targets 3.7\,$\arcsec$ and 4\,$\arcsec$ away from TOI-6447 and TOI-7295, respectively. Light curves of both the TOIs and the contaminants were extracted and detrended using \textsc{AstroImageJ} with offset apertures in the same observation frame. In Figure~\ref{fig:planets} the left-hand panels show the light curves using apertures centred on TOI-6447 and TOI-7295 and the right-hand panels show the light curves using apertures around the nearby target found to be hosting the apparent transit. The results are further discussed in Section~\ref{sec:6447} and~\ref{sec:7295}.

\section{Speckle Imaging}
\label{sec:speck}
High resolution speckle imaging contrast curves are available for six targets in our sample. These are used to probe angular separations of up to 3\,$\arcsec$ from the target star for stellar companions of similar magnitudes. A full list of observations available for each target is shown in Table~\ref{tab:obs}.

\begin{table*}
    \caption{The observations used in our analyses of each target. Dates are the night of the observation in UT and the cadences correspond to the \textit{TESS} sectors.}
    \centering
    \begin{tabular}[h]{lcccccc}
    \hline
    TOI & \textit{TESS} Sector & Cadence (s) & Gemini South & SOAR & MuSCAT3 & MuSCAT4 \\
    \hline
    1966 & 11, 38, 64 & 1800, 120, 20 & & 2021-07-14 & & 2025-06-20 \\
    3255 & 11, 38, 64 & 1800, 600, 120 & 2026-04-29  &  &  & 2025-06-19  \\
    4285 &  12, 13, 39, 66, 93 & 1800, 1800, 600, 120, 120 &  & 2022-06-10  &  & 2025-07-16 \\
    4873 & 10, 37, 64 & 1800, 600, 120 & & 2022-03-20  &  & 2025-04-05 \\
    5011 & 11, 38, 65, 66, 93 & 1800, 600, 120, 120, 120 & & & & 2025-06-11 \\
    5936 & 55, 82 & 600, 120 & & &  & 2025-04-18 \\
    6447 & 61, 88, 99 & 200, 120, 600 & & & 2025-03-02 &  \\
    6747 & 12, 13, 39, 66, 93, 100 & 1800, 1800, 600, 200, 120, 20 & 2025-05-11 & & & 2025-08-21 \\
    6775 & 27, 67, 94 & 600, 200, 200 & 2025-05-13 & & & 2025-08-17 \\
    7295 & 14, 15, 41, 55, 82 & 1800, 1800, 600, 600, 200 & & & 2025-06-07 &  \\
    \hline
    \end{tabular}
    \label{tab:obs}
\end{table*}

\subsection{Gemini-8m Imaging}
\label{sec:Gemini}

Three of our targets were observed using the Zorro speckle instrument \citep{scott2021} on the Gemini South 8-m telescope on the dates listed in Table~\ref{tab:obs}. Zorro provides simultaneous speckle imaging in two bands (separated by a dichroic at 674~nm) with output data products including a reconstructed image with robust contrast limits on companion detections. We used the 562nm and 832nm filters, which have FWHMs of 44nm and 40nm, respectively, which is the standard configuration for speckle imaging with Zorro. We obtained eight sets  of data for TOI-3255 and TOI-6775, and seven for TOI-6747, each consisting of 1000 frames with a 60ms exposure time. The data were subjected to Fourier analysis in our standard reduction pipeline described in \citet{howell2011} and \citet{horch2011}.

\begin{figure}
    \centering
    \includegraphics[width=\linewidth]{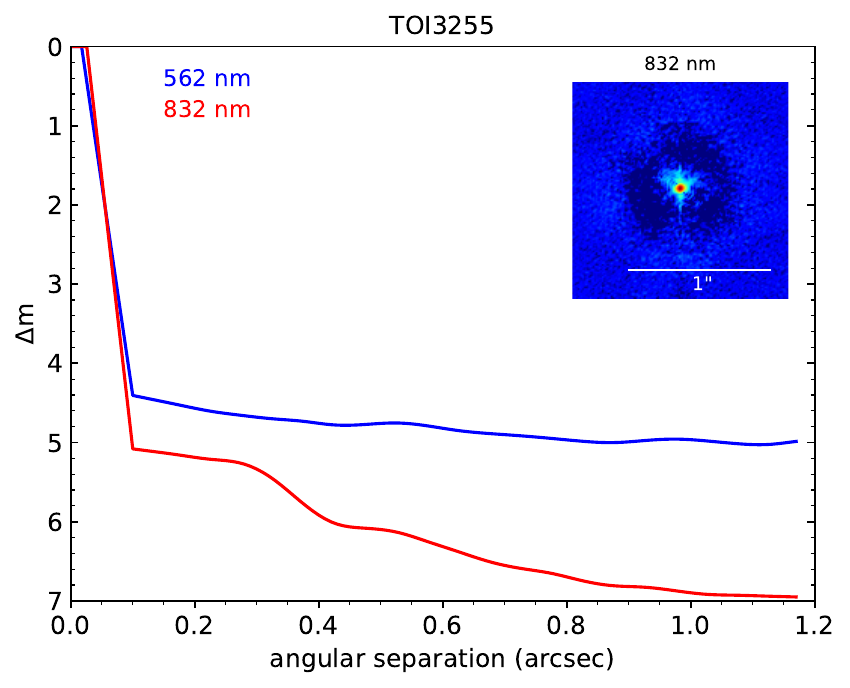}
    \caption{Plot showing the 5$\sigma$ speckle imaging contrast curves in both filters as a function of the angular separation out to 1.2\,$\arcsec$. The inset shows the reconstructed 832nm image with a 1\,$\arcsec$ scale bar. The star, TOI-3255, was found to have no close companions from the diffraction limit out to 1.2\,$\arcsec$ to within the contrast levels achieved.}
    \label{fig:Gemini}
\end{figure}

Figure~\ref{fig:Gemini} shows the final contrast curves and 832nm reconstructed speckle image for TOI-3255 and Figure~\ref{fig:speck} for TOI-6775 and TOI-6747. We find all three targets to be single stars with no companion within ~4-7 magnitudes of the target star from the diffraction limit of the telescope (20 mas) out to 1.2\,$\arcsec$. At the distance of TOI-3255 (d = 246.6\,pc), these angular limits correspond to spatial limits of 4.9 to 296\,AU. For TOI-6747 (d = 472.7\,pc) and TOI-6775 (d = 740.1\,pc), these angular limits correspond to 9.5 to 567\,AU and 14.8 to 888\,AU, respectively.

\subsection{SOAR}
\label{sec:SOAR}

Three of our targets were observed with the speckle imager on the 4.1m Southern Astrophysical Research (\textit{SOAR}) telescope \citep{Tokovinin2018}, observing in Cousins I-band, a similar visible bandpass as \textit{TESS}. More details of the observations within the \textit{SOAR} \textit{TESS} survey are available in \cite{Ziegler2019} and the dates are listed in Table~\ref{tab:obs}. The observations of TOI-1966, TOI-4285, and TOI-4873 were sensitive to companions stars at an angular distance of $1\arcsec$ from the target and fainter than the target by 5.5, 3.5, and 4.3\,magnitudes, respectively.

The 5\,$\sigma$ detection sensitivity and speckle auto-correlation functions from the observations are shown in Figure~\ref{fig:speck} and for all three of these targets no nearby stars were detected between 0.7\,$\arcsec$ and 3\,$\arcsec$ in the SOAR observations. At the distances of TOI-1966 (d = 245.2\,pc), TOI-4285 (d = 744.8\,pc), and TOI-4873 (d = 547.7\,pc) these angular limits corresponds to spatial limits of 170-740\,AU, 520-2230\,AU, and  380-1640\,AU, respectively.

\section{Photometric Analysis}
\label{sec:Analysis}

\subsection{Chromatic Joint Fit}

For each target, we performed a joint fit of the \textit{TESS} and MuSCAT3/4 data using \textsc{exoplanet} \citep{F-M2021} to create a Keplerian orbit model and \textsc{PyMC3} \citep{pymc3} to draw samples from posteriors using Markov chain Monte Carlo (MCMC) methods. The model was parametrised by the stellar mass $M_\ast$ and radius $R_\ast$, the orbital period $P$, and time of midtransit $T_0$, the eccentricity $e$, and the argument of periastron $\omega$, which were assigned wide prior distributions, the same as those listed in Table~\ref{tab:priors}. The impact parameter $b$, radius ratio $R_\mathrm{p}/R_\ast$, and limb darkening coefficients were parametrised separately for each instrument waveband such that the depth of the transit was able to vary per wavelength. Additionally, a white noise parameter was included separately for each instrument to account for instrumental effects and short-scale stellar activity. For TOI-1966 a Gaussian Process (GP) model was included prior to the transit fit using \textsc{exoplanet} to remove strong stellar variation in the light curve (Figure~\ref{fig:GP}).

The prior distributions for the TESS light curves were centred around values found on the {\sc EXOFOP-TESS} website\footnote{\url{https://exofop.ipac.caltech.edu/tess/target.php?id=295541511}} and then optimised by maximising the log posterior using the custom non-linear optimisation framework from \textsc{PYMC3} before being used in the MCMC fit. For the MuSCAT3/4 data, an initial fit was done using \textsc{AstroImageJ} \citep{AIJ} and the results were used to centre wide uniform priors on $R_\mathrm{p}/R_\ast$ and the limb darkening parameters before optimisation. We drew 300,000 samples (20 chains, 5,000 discarded as tuning per chain). In some cases the MCMC fit did not converge as the exoplanet model failed for the false positive stellar eclipses. For these cases, we use the pre-MCMC optimised values and propagate uncertainties from the curvature of the log-posterior. For TOI-6447 and TOI-7295 this was repeated using the light curve from the nearby targets, found to be the host of the apparent transit. The results are presented in Figures~\ref{fig:TESS} and~\ref{fig:planets}. The results for each target are detailed and discussed in Section~\ref{sec:Results}.

\subsection{SED modelling}
\label{sec:SED}

\begin{figure*}
    \centering
    \includegraphics[width=0.7\linewidth,trim=80 70 50 50,clip]{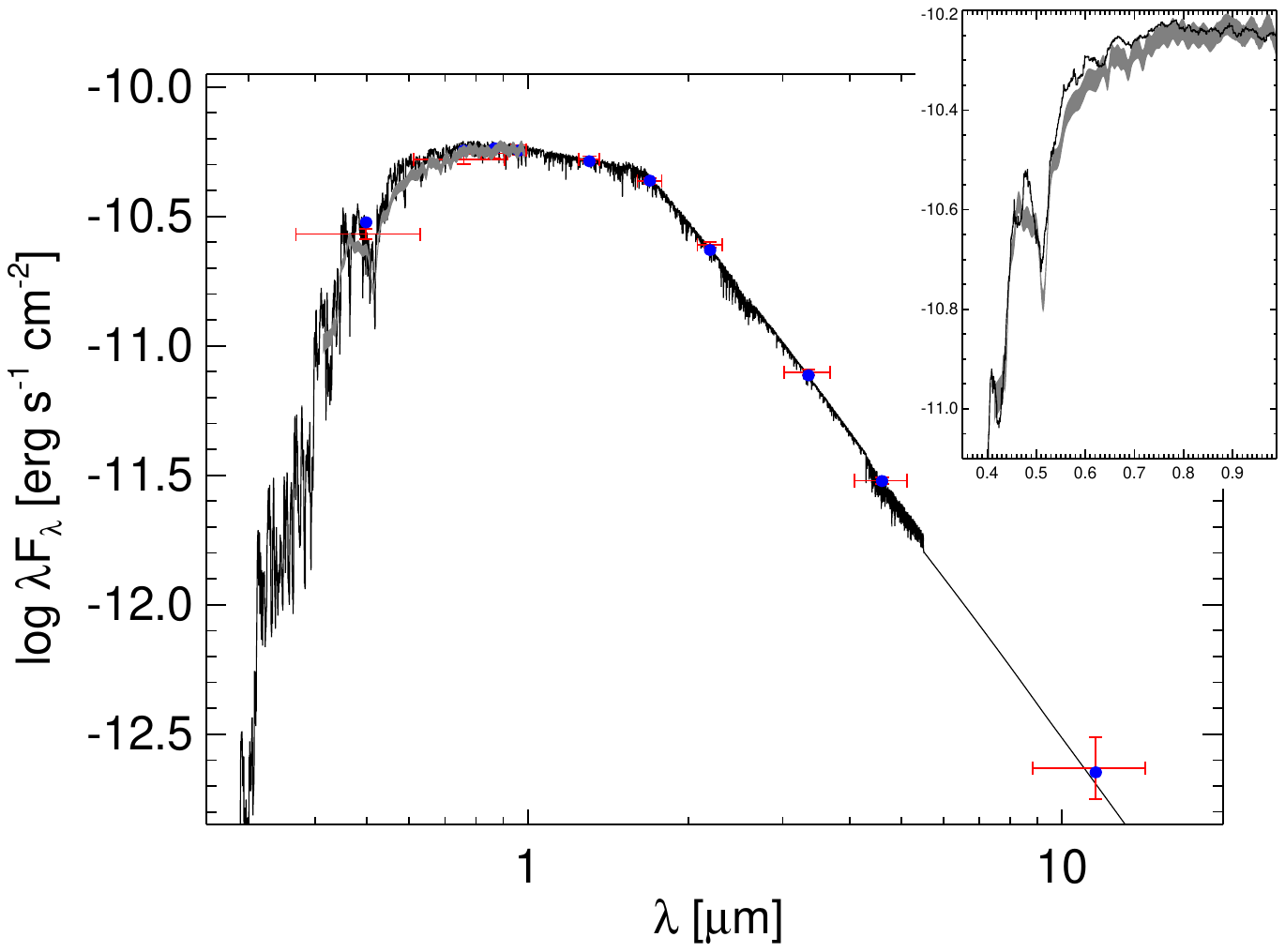}
    \caption{Spectral energy distribution (SED) fit for TOI-3255 showing the observed broadband photometry and the best-fit stellar atmosphere model with corresponding band-integrated model fluxes. The SED-derived parameters are listed in Table~\ref{tab:SED}}
    \label{fig:SED}
\end{figure*}

TOI-3255 displayed an achromatic transit, hence TOI-3255\,b is validated as a planet candidate. To further constrain the stellar parameters of TOI-3255 we performed spectral energy distribution (SED) modelling. We fit synthetic stellar atmosphere models to observed broadband fluxes ranging from ultraviolet to mid-infrared wavelengths, following methods set out in \citet{Stassun2017} and \citet{Stassun2018}. Given there are no spectroscopic priors, the SED was freely sampled and modelled with Kurucz stellar atmospheres \citep{Kurucz} constrained by the photometry and \textit{Gaia} parallax. Figure~\ref{fig:SED} shows the best-fit SED. The resulting visual extinction ($A_V$), bolometric flux, bolometric luminosity, and stellar radius are reported in Table~\ref{tab:SED}, along with the stellar mass derived with empirical mass-radius relations from \citet{Torres}. The uncertainties should be considered lower limits as there are potential systematic biases, for example, from assumptions made in the stellar atmosphere models or differing photometric calibrations of observed fluxes \citep{Stassun2018}.

\begin{table}
 \caption{Stellar parameters of TOI-3255.}
 \centering
 \label{tab:SED}
  \begin{tabular}{llr}
   \hline
   Parameter & Unit & Value \\
   \hline\\
   {\textbf{Identifiers}}\\
    TIC ID & - & 83395136\\
    RA & (J2000) & 14:19:52.11\\
    Dec. & (J2000) & -28:55:15.93 \\
    {\textbf{Astrometric Parameters}*}\\
    Parallax & mas &$3.87\pm0.02$\\
    Distance & pc & $246.6\pm2.3$\\
    {\textbf{Photometric Parameters}**}\\
    \textit{TESS}-mag & mag & 13.25\\
    V-mag & mag & 14.46\\
    {\textbf{Bulk Parameters}***}\\
   log($g$)* & cm\,s$^{-2}$ & 4.51\\
   $T_{\rm eff}$& K & $4585\pm 70$\\
   $[$Fe/H$]$ & dex & $0.75\pm0.5$\\
   Bolometric Flux & erg/s/cm$^2$ & $9.48\pm0.11\times10^{-11}$\\
   Bolometric Luminosity & $L_\odot$ & $0.1977\pm0.0026$\\
   Extinction Av & $mag$ & $0.20\pm0.02$\\
   Radius & $R_{\odot}$ & $0.705\pm0.022$\\
   Mass**** & $M_{\odot}$ & $0.84\pm0.05$\\
   Density & g\,cm$^{-3}$ & $3.38\pm0.37$\\
   Spectral type & & K4V\\
   \hline
   \multicolumn{3}{l}{\footnotesize{* Astrometric parameters are taken from \textit{Gaia} Data Release 3}} \\ 
   \multicolumn{3}{l}{\footnotesize{\citep[DR3;][]{Gaia_DR3_Release_Summary_2023}}}\\
   \multicolumn{3}{l}{\footnotesize{** Photometric parameters are taken from the TESS Input Catalogue}} \\ 
   \multicolumn{3}{l}{\footnotesize{\citep[TICv8.2;][]{paegert2021}}}\\
   \multicolumn{3}{l}{\footnotesize{*** Resulting parameters from SED modelling as described in Section~\ref{sec:SED}}}\\
   \multicolumn{3}{l}{\footnotesize{**** Derived using \citet{torres2010}}}
 \end{tabular}
\end{table}

\subsection{Planetary Joint Fit}

Since TOI-3255 displayed an achromatic transit and is consequently validated as a planet candidate, we ran a new joint fit with a single $R_\mathrm{p}/R_\ast$ parameter for all wavebands, only allowing the normalisation, limb-darkening coefficients, and white noise parameters to vary between wavebands. Apart from the stellar radius and mass, for which we used results from our SED modelling (Section~\ref{sec:SED}, we used uninformed, wide priors and drew 300,000 new samples (20 chains, 5,000 discarded as tuning per chain). Since the resulting eccentricity was $0.20^{+0.29}_{-0.14}$, which is consistent with zero within 1.5$\sigma$, we reran the fit with a fixed circular eccentricity to reduce degeneracies. The priors and results can be seen in Table~\ref{tab:priors}. The results are further detailed in Section~\ref{sec:Results}. 

\begin{table*}
 \caption{Prior distributions and fitted values for instrumental, stellar, and planetary parameters of TOI-3255\,b.}
 \label{tab:priors}
  \begin{tabular}{p{0.38\linewidth}p{0.17\linewidth}p{0.2\linewidth}r}
   \hline
   Parameter & Unit & Prior Distribution* & Fit Value \\
   \hline\\
   \multicolumn{4}{l}{---------------------------------------------------------------------------------------- Fitted Parameters ----------------------------------------------------------------------------------------}\\[2pt]
   {\textbf{Photometry}}\\
   Mean (Sector 11) & - & $\mathcal{N}\left(0,1\right)$ & $0.9\pm10.3\times10^{-5}$\\
   Mean (Sector 38) & - & $\mathcal{N}\left(0,1\right)$ & $16.6\pm8.8\times10^{-5}$\\
   Mean (Sector 64) & - & $\mathcal{N}\left(0,1\right)$ & $14.4\pm6.7\times10^{-5}$\\
   Mean (LCOGT $g'$) & - & $\mathcal{N}\left(0,1\right)$ & $5.2\pm2.5\times10^{-4}$\\
   Mean (LCOGT $r'$) & - & $\mathcal{N}\left(0,1\right)$ & $3.2\pm1.4\times10^{-4}$\\
   Mean (LCOGT $i'$) & - & $\mathcal{N}\left(0,1\right)$ & $-4.6\pm1.6\times10^{-4}$\\
   Mean (LCOGT $z_s$) & - & $\mathcal{N}\left(0,1\right)$ & $-1.9\pm1.4\times10^{-4}$\\
   Limb-darkening coefficient (TESS) $u_1$**& - & \cite{Kipping} & $1.00^{+0.18}_{-0.22}$\\
   Limb-darkening coefficient (TESS) $u_2$& - & \cite{Kipping} & $-0.41^{+0.22}_{-0.14}$\\
   Limb-darkening coefficient (LCOGT $g'$ ) $u_1$& - & \cite{Kipping} & $0.67^{+0.33}_{-0.34}$\\
   Limb-darkening coefficient (LCOGT $g'$) $u_2$& - & \cite{Kipping} & $0.17^{+0.38}_{-0.39}$\\
   Limb-darkening coefficient (LCOGT $r'$ ) $u_1$& - & \cite{Kipping} & $0.52^{+0.22}_{-0.25}$\\
   Limb-darkening coefficient (LCOGT $r'$) $u_2$& - & \cite{Kipping} & $-0.02^{+0.30}_{-0.24}$\\
   Limb-darkening coefficient (LCOGT $i'$ ) $u_1$& - & \cite{Kipping} & $0.11^{+0.14}_{-0.08}$\\
   Limb-darkening coefficient (LCOGT $i'$) $u_2$& - & \cite{Kipping} & $0.22^{+0.20}_{-0.19}$\\
   Limb-darkening coefficient (LCOGT $z_s$ ) $u_1$& - & \cite{Kipping} & $0.26^{+0.21}_{-0.17}$\\
   Limb-darkening coefficient (LCOGT $z_s$) $u_2$& - & \cite{Kipping} & $0.11^{+0.24}_{-0.23}$\\
   \\{\textbf{TOI-3255}}\\
   Mass $M_{\ast}$ & $\mathrm{M}_{\odot}$ & $\mathcal{N}_{\mathcal{B}}\left(0.84,0.5,0.0,2.0\right)$ & $0.90^{+0.40}_{-0.35}$\\
   Radius $R_{\ast}$ & $\mathrm{R}_{\odot}$ & $\mathcal{N}_{\mathcal{B}}\left(0.705,0.2,0.0,2.0\right)$ & $0.76^{+0.10}_{-0.12}$\\
  \\ {\textbf{TOI-3255\,b}}\\
   Orbital Period \textit{P} & days & $\mathcal{U}\left(2,2.5\right)$ & $2.245822\pm0.000001$\\
   Midtransit Time $T_0$& BJD-2457000 & $\mathcal{U}\left(3845.5,3846.5\right)$ & $3846.0951\pm0.00015$\\
   Eccentricity \textit{e} & - & fixed & $0.0$\\
   Argument of Periastron $\omega$ & deg & fixed & $0.0$\\
   Radius Ratio $R_\text{p}/R_\odot$ & - & $\mathcal{U}\left(0.001,0.5\right)$ & $0.112\pm0.001$\\
   Impact Parameter \textit{b} & - & $\mathcal{U}\left(0,1+R_\text{p}/R_{\ast}\right)$ & $0.71^{+0.02}_{-0.03}$\\
   \\ \multicolumn{4}{l}{---------------------------------------------------------------------------------------- Derived Parameters -------------------------------------------------------------------------------------}\\[2pt]   
   Semi-Major Axis \textit{a} & AU & & $0.032\pm0.004$\\
   Radius $R_\text{p}$ & R$_\oplus$ & & $9.3^{+1.3}_{-1.4}$\\
   Inclination \textit{i} & rad & & $1.493\pm0.005$\\
   Longitude of Ascending Node $\Omega$ & rad & & $-0.03\pm{2.16}$\\
   Equilibrium Temperature $T_\text{eq}$ & K & & $1073^{+16}_{-17}$\\
   Insolation Flux \textit{S} & $\mathrm{S}_\oplus$ & & $219\pm14$\\
   \hline
   \multicolumn{4}{l}{\footnotesize{*$\mathcal{N}\left(\mu,\sigma\right)$ denotes a normal distribution with a mean $\mu$ and a standard deviation $\sigma$.}}\\
   \multicolumn{4}{l}{\footnotesize{$\mathcal{N}_{\mathcal{B}}\left(\mu,\sigma,a,b\right)$ denotes a bounded normal distribution with lower bound a and upper bound b.}}\\
   \multicolumn{4}{l}{\footnotesize{$\mathcal{U}\left(a,b\right)$ denotes a uniform distribution with lower bound a and upper bound b.}}\\
   \multicolumn{4}{l}{\footnotesize{**The distributions for limb-darkening coefficients are built into the \textsc{exoplanet} framework, using $\mathcal{U}\left(0,1\right)$ for $q_1$ and $q_2$ and then transforming to $u_1$ and $u_2$.}}\\
 \end{tabular}
\end{table*}

\section{Vetting Pipelines}
\label{sec:Vetting}

In the following sections, we test our findings with three vetting and validation pipelines, \textsc{leo-vetter}, \textsc{RAVEN}, and \textsc{triceratops+}. Table~\ref{tab:summary} summarises all results and Section~\ref{sec:Results} details the pipeline results and compares them to the observational results. 

\subsection{Leo-vetter}
\label{sec:Leovetter}

\textsc{leo-vetter}\footnote{\url{https://github.com/mkunimoto/LEO-vetter} Accessed: 08/06/2026} \citep{Kunimoto_2025} is a vetting pipeline used to identify false alarms (FAs), signals created by instrumental noise and systematics rather than planet transit, and False Positives (FPs) caused by other astrophysical events. 

\textsc{leo-vetter} uses the framework of \textsc{RoboVetter} \citep{Coughlin_2016}, which was designed for \textit{Kepler} light curves, and applies it to \textit{TESS}. \textsc{leo-vetter} evaluates the planetary transit candidates based on diagnostic tests. These tests are a combination of tests already present in \textit{Kepler}'s \textsc{RoboVetter} and further tests that have been developed for \textit{TESS},  e.g. \citet{Eschen2024}. With this, \textsc{leo-vetter} includes 12 FA tests, assessing the symmetry, signal-to-noise ratio, and transit shapes, and 5 FP tests; checking the candidate size is physical, the transit is not v-shaped, there is not a significant nearby secondary star (following \citet{Bryson2013}), and the transit depth does not show an odd-even pattern. The thresholds to pass the tests were optimised for \textit{TESS} using injection-recovery tests \citep{Kunimoto_2025}. We ran the \textsc{leo-vetter} on a flux- and pixel-level on all available QLP light curves for each target \citep{Huang_2020} and the vetting determination (i.e. PC, FA or FP) as well as the reasoning for FAs and FPs are presented in Table~\ref{tab:leovetter}.

\begin{table}
\centering
\caption{Vetting results from \textsc{leo-vetter}.}
\begin{tabular}{| l | c | r}
\hline
TOI & \textsc{leo-vetter} D & Failed test \\
\hline
1966 & FA & unphysical transit orbit \\
3255 & PC & - \\
4285 & PC & - \\
4873 & PC & - \\
5011 & PC & - \\
5936 & FA/FP & signal too weak\\
 & & events not unique in phased light curve\\
 & & inconsistent transit depths\\
 & &  bad transit model fit\\
 & &  inconsistent transit SNRs\\
 & &  significant secondary\\
6447 & FA/FP & signal too weak\\
 & &  not enough valid transits\\
 & &  events not unique in phased light curve\\
 & &  inconsistent transit SNRs\\
 & &  significant secondary\\
 & &  off-target\\
6747 & FA & inconsistent transit SNRs \\
6775 & FA/FP & inconsistent transit SNRs\\
 & & odd even transit difference\\
7295 & PC & - \\
\hline
\end{tabular}
\label{tab:leovetter}
\end{table}

\subsection{RAVEN}
\label{sec:Raven}

\textsc{RAVEN}\footnote{\url{https://github.com/ahadjigeorghiou/RAVEN-Pipeline} Accessed: 21/08/2025 \url{https://huggingface.co/spaces/ahadjigeorghiou/RAVEN-Pipeline}} \citep{hadjigeorghiou2025ravenrankingvalidationexoplanets} is a vetting and validation pipeline designed for TESS-SPOC observations.
The core idea of \textsc{RAVEN} is to estimate the probability that a transit-like signal is caused by a genuine planet rather than by astrophysical or instrumental FP scenarios. It uses machine learning classifiers trained on synthetic planet and FP light curves injected into \textit{TESS} data, together with scenario-specific prior probabilities and positional probabilities \citep{Hadjigeorghiou_2023}, to compute posterior planet probabilities for each candidate. By comparing the planet hypothesis against individual FP scenarios, RAVEN provides both an automated ranking metric and a statistical validation criterion for high-confidence \textit{TESS} planet candidates.
Please refer to \citet{hadjigeorghiou2025ravenrankingvalidationexoplanets} for more details.

The published version of \textsc{RAVEN} is designed for TESS-SPOC light curves, so required modification for use with QLP light curves. To do so, we bypassed the positional probability calculation, which derives centroid-based probabilities for the eclipse arising from a known nearby star, because QLP data lack some of the centroid and crowding information. As a result, the posterior probability is based solely on the machine learning score and priors. We also use data beyond sector 55, whereas the machine learning classifiers were trained only on the first 55 sectors. In most cases, this should have only minor effect, although specific systematics only arising in later sectors may not be identified as strongly.

All of our targets have successfully observed transits from the ground. Hence, in each case, the Non-Simulated False Positive (NSFP) scenario, typically instrumental or stellar variability, can be ruled out. Our modified \textsc{RAVEN} pipeline is unable to test for Nearby Transiting Planet (NTP), Nearby Eclipsing Binary (NEB), and Nearby Hierarchical Eclipsing Binary (NHEB) scenarios. In most cases, these nearby scenarios are already ruled out by ground-based observations and so are unaffected. However, the ground-based observations of TOI-7295 and TOI-6447 found the apparent transit event to originate from a nearby target so the modified \textsc{RAVEN} results are incomplete for these two targets. The planet probabilities for an Eclipsing Binary (EB), Hierarchical Eclipsing Binary (HEB), Background Eclipsing Binary (BEB), and Hierarchical Transiting Planet (HTP) scenarios are reported in Table~\ref{tab:raven}.


\begin{table}
\caption{Results from our modified \textsc{RAVEN} pipeline.}
{\centering
\begin{tabular}{| l | l | l | l | l | r |}
\hline
TOI & EB & HEB* & BEB & HTP & \textsc{RAVEN} D**\\
\hline
1966 & 0.9890 & \textbf{0.0025}*** & 0.9962 & \textbf{0.0071} & FP\\
3255 & 0.9976 & 0.9998 & 1.0000 & 0.9996 & VPC\\
4285 & 0.9845 & \textbf{0.6797} & 0.9966 & 0.9789 & FP\\
4873 & 0.9977 & \textbf{0.5562} & 0.9998 & 0.9155 & FP\\
5011 & 0.9992 & 0.9839 & 0.9999 & 0.9973 & PC\\
5936 & 0.9930 & \textbf{0.6276} & 0.9995 & 0.9353 & FP\\
6447 & 0.9969 & 0.9447 & 0.9991 & 0.9924 & PC\\
6747 & 0.9991 & \textbf{0.8767} & 0.9991 & 0.9545 & FP\\
6775 & 0.9838 & \textbf{0.7338} & 0.9953 & \textbf{0.8265} & FP\\
7295 & 0.9957 & \textbf{0.8027} & 0.9973 & 0.9573 & FP\\
\hline
\end{tabular}
\par}
\footnotesize{* Note that \textsc{RAVEN} denotes a hierarchical triple system as HEB.}\\
\footnotesize{** The final column, \textsc{RAVEN} D, contains the \textsc{RAVEN} dispositions found via the method described in Section~\ref{sec:Raven}. A validated planet candidate disposition (VPC) requires planet probabilities $>0.99$ and PC denotes the targets which remain unvalidated planet candidates according to \textsc{RAVEN}.}\\
\footnotesize{*** Results in bold have planet probability $<0.9$, meaning the planetary transit scenario is not strongly preferred to the FP scenario and the target is not vetted.}
\label{tab:raven}
\end{table}

\subsection{Triceratops+}
\label{sec:Triceratops}

We also used \textsc{triceratops+}\footnote{\url{https://github.com/JGB276/TRICERATOPS-plus} Accessed: 29/09/2025}, to compute the False Positive Probability (FPP) and Nearby False Positive Probability (NFPP). The FPP is the probability that a transit signal does not originate from a planet transiting the target star. The NFPP is the probability that the observed transit signal originates from a nearby resolved star, not the target star. We input the \textit{TESS} photometry and multi-wavelength photometry from MuSCAT3/4, as well as speckle contrast curves where available, and the SDSS \textit{g}, \textit{r}, \textit{i}, \textit{z} magnitudes from the PanSTARRS catalogue \citep{chambers2019panstarrs1surveys,Flewelling_2020}. Following the method set out in \citep{barrientos2025validationtessplanetcandidates}, we also generated a synthetic population of stars, based on the galactic coordinates of the target, with \textsc{trilegal} \citep{Trilegal} to better estimate the SDSS \textit{g}, \textit{r}, \textit{i}, \textit{z} magnitudes of nearby stars. 

For each target, we ran \textsc{triceratops+} 10 times and report the resulting average and 68\% confidence interval of the FPP (and NFPP) in Table~\ref{tab:FPPS}. \textsc{triceratops+} takes into account various FP scenarios as described in \citet{Giacalone_triceratops}, where compact hierarchical triple systems are denoted as SEB/SEBx2P (An unresolved bound companion with an eclipsing binary around the secondary star). For most of our targets, the ground-based observations ruled out events on nearby resolved stars, producing $\mathrm{NFPP}=0$. Exceptionally, the ground-based observations of TOI-6447 revealed the apparent transits to be off-target. In this case, the secondary target is also resolved in \textit{Gaia} DR3. We adopt the default of solar effective temperature, mass, and radius parameters for the secondary target to allow \textsc{triceratops+} to calculate probabilities just for various NFPP scenarios. 
TOI-6775 and TOI-7295 are omitted from this analysis because they don't have SPOC light curves. 

\begin{table*} 
\caption{False positive probabilities for each planet candidate and the $68\%$ confidence interval, calculated with \textsc{triceratops+}.}
{\centering
\begin{tabular}{lcccccc}
\hline
TOI & FPP & FPP CI & NFPP & NFPP CI & \textsc{triceratops+} D* & \\
\hline
1966 & 1.000 & (1.000, 1.000) & 0.000 & (0.000, 0.000) & FP & SEBx2P**\\
3255 & $2.338 \times 10^{-5}$ & ($1.558 \times 10^{-5}$, $3.118 \times 10^{-5}$) & 0.000 & (0.000, 0.000) & VPC\\
4285 & 1.000 & (1.000, 1.000) & 0.000 & (0.000, 0.000) & FP & BEBx2P\\
4873 & 1.000 & (1.000, 1.000) & 0.000 & (0.000, 0.000) & FP & BEBx2P\\
5011 & 0.090 & (0.073, 0.107) & 0.000 & (0.000, 0.000) & I &\\
5936 & 1.000 & (1.000, 1.000) & 0.000 & (0.000, 0.000) & FP & BEBx2P\\
6447 & 1.000 & (1.000, 1.000) & 1.000 & (1.000, 1.000) & NFP & NEB\\
6747 & 1.000 & (1.000, 1.000) & 0.000 & (0.000, 0.000) & FP & BEBx2P/SEBx2P \\
6775*** & - & - & - & - & \\
7295 & - & - & - & - & \\
\hline
\end{tabular}
\par}
\raggedright
\footnotesize{* The column, '\textsc{triceratops+} D', contains the dispositions, found via the methods described in Section~\ref{sec:Triceratops}. VPC disposition requires FPP $<1.5\%$ and NFPP $<0.1\%$ and FP denotes FPP $>70\%$ as defined in \citep{Giacalone_triceratops}. I is inconclusive.}\\
\footnotesize{** For candidates that are classified as false positives, we list the scenarios that are significantly contributing (relative probability $>10\%$) to the overall false positive probability.}\\
\footnotesize{*** There are no values for TOI-6775 and TOI-7295 because they have no SPOC light curves.}
\label{tab:FPPS}
\end{table*}

\subsection{Prior Probabilities}
\label{sec:BEBexplaination}

While \textsc{RAVEN} and \textsc{triceratops+} agree on the validated planet in our sample, they disagree on the nature of the FPs. In four cases, \textsc{triceratops+} finds the most probable scenario to be an unresolved background star hosting an eclipsing binary with a period twice that of the apparent planetary period \citep[BEBx2P;][]{Giacalone_triceratops} whilst \textsc{RAVEN} finds HEB to be most likely. We suspect the reason for this disagreement is the prior probabilities placed on the BEB and HEB/SEB scenarios.
Considering the components that make up the prior probabilities, both BEBs and HTSs require an eclipsing binary of the right brightness and mass ratios that can produce dilution capable of mimicking planetary transits whilst simultaneously avoiding detection in centroid analyses and also at a separation less than $\sim2.2$\,$\arcsec$ that isn't resolved by \textit{Gaia} \citep{Brandeker2019, Fressin_2013, 2010ApJS..190....1R}. However, the BEB scenario is further limited by the probability of a background star to fall within the small angular region where it would not have been already detected by \textit{Gaia}. We can calculate this as a Poisson probability by;
\begin{equation}
    P_{bg} = 1 - \exp\left(-\frac{N_\textrm{stars}\pi(2.2\arcsec)^2}{\textrm{sky area}}\right),
\end{equation}
where $N_\textrm{stars}$ is the number of stars within the sky area. For \textsc{triceratops+}, this is the number of stars, generated by \textsc{trilegal} within a sky area of 0.1\,deg$^2$, with magnitudes brighter than the target star and no fainter than $\textrm{Tmag}=21$. For \textsc{RAVEN}, $N_\textrm{stars}$ is also generated by \textsc{trilegal}, within a sky area of 1\,deg$^2$ and with magnitude limits brighter than the target star, but the faint-end limit is calculated by;
\begin{equation}
    \textrm{Tmag} < \textrm{Tmag}_{\textrm{target}} - 2.5 \times \log(\textrm{depth}_{\textrm{ppm}}*1e-6),
\end{equation}
which gives magnitudes between 17.5--20.5 for each target.

To test whether the discrepancy between these pipelines' results is caused, at least in part, by differences in the background probabilities, we modified their source code to save the intermediate prior background probabilities for the BEB scenario (BEBx2P for \textsc{triceratops+}). We note \textsc{triceratops+} generates it's priors in log-space and as a function of $\Delta$\,mag, so we calculate a mean of the exponentials of the priors. For comparison, we also calculated the background probability for each target using $N_\textrm{stars}$ as the number of stars in the \textit{Gaia} catalog within a 6\,arcmin radius of the target, adopting the magnitude limits used by \textsc{RAVEN}. The resulting probabilities can be found in Table~\ref{tab:bkgpriors}. Most of our targets have a $<2\%$ probability of at least one background star. TOI-7295 has a higher probability of $5.62\%$ due to the more crowded field (Figure~\ref{fig:tpf}). We find \textsc{RAVEN} very closely represents the probabilities of at least one background star falling within a $2.2$\,$\arcsec$ that we find from \textit{Gaia} and so favour the \textsc{RAVEN} results over \textsc{triceratops} when drawing our conclusions in Section~\ref{sec:Results}.

 Note that the background star must also be a binary with appropriate orbital period, which further reduces these probabilities. Conversely, triple star systems have an occurrence rate $\sim12\%$ \citep{Moe_2017}, dependent on stellar type and before considering orbital requirements for eclipse. Additionally, their compact nature means the companions always fall within the instrument aperture, giving a higher prior probability for HTS scenarios than BEBs and further supporting the results of \textsc{RAVEN} over \textsc{triceratops}.

\begin{table}
\caption{The probabilities of finding at least one background star within a radius of 2.2\,$\arcsec$.}
\centering
\begin{tabular}{lccc}  
\hline
TOI & $P_{bg, \textrm{\textit{Gaia}}}$ & $P_{bg, \textrm{RAVEN}}$ & $P_{bg, \textrm{Triceratops+}}$\\
\hline
1966 & 1.01\% & 0.96\% & 23.29\% \\
3255 & 0.60\% & 0.61\% & 2.39\% \\
4285 & 1.69\% & 2.10\% & 20.08\% \\
4873 & 0.40\% & 0.45\% & 9.12\% \\
5011 & 1.45\% & 1.93\% & 16.49\% \\
5936 & 0.85\% & 1.16\% & 13.47\% \\
6447 & 0.60\% & 0.82\% & 11.14\% \\
6747 & 1.39\% & 2.05\% & 15.73\% \\
6775 & 1.30\% & 2.08\% & - \\
7295 & 5.62\% & 7.70\% & - \\
\hline
\end{tabular}
\label{tab:bkgpriors}
\end{table}

\section{Results}
\label{sec:Results}

\begin{table*} 
    \caption{Summary of observational and computational results.}
    \centering
    \begin{tabular}{lcccccc}
    \hline
    \multirow{3}{*}{TOI} & \multirow{3}{*}{Depth Difference (ppt)} & \multirow{3}{*}{Significance ($\sigma$)} & \multicolumn{4}{c}{Dispositions}\\
     & & & \textsc{leo-vetter} & \textsc{triceratops+} & \textsc{RAVEN} & This work \\
     & ($\delta_{z_s}-\delta_{g'}$) & & Section~\ref{sec:Leovetter} & Section~\ref{sec:Triceratops} & Section~\ref{sec:Raven} & \\
    \hline
1966 & $0.21\pm0.13$ & 1.7 & FA & SEBx2P & HEB/HTP & I\\
3255 & $0.45\pm1.00$& 0.4 & PC & VPC & VPC & VPC\\
4285 & $12.5\pm0.7$ & 17.5 & PC & BEBx2P & HEB & HTS\\
4873 & $14.4\pm1.6$ & 8.8 & PC & BEBx2P & HEB & HTS\\
5011 & $2.30\pm1.57$ & 1.5 & PC & I & PC & I\\
5936 & $7.48\pm0.44$ & 17.0& FA/FP & BEBx2P & HEB & HTS\\
6447 & $-7.42\pm3.16$ & 2.3 & FA/FP & NEB & PC & HTS\\
6747 & $2.05\pm0.42$ & 4.9 & FA & BEBx2P/SEBx2P & HEB & HTS\\
6775 & $8.60\pm0.30$ & 29.0 & FA/FP & - & HEB/HTP & HTS\\
7295 & $8.84\pm0.18$ & 49.6 & PC & - & HEB & HTS\\
\hline
    \end{tabular}
    \label{tab:summary}
\end{table*}

\subsection{Validated Planets}
\subsubsection{TOI-3255}
We validate TOI-3255\,b as a planet with radius $9.3^{+1.3}_{-1.4}R_\oplus$ and period $2.245822\pm{0.000001}$\,days. It orbits a K-dwarf star with mass $0.90^{+0.40}_{-0.35}M_\odot$, radius $0.76^{+0.10}_{-0.12}R_\odot$, and effective temperature $4585\pm70$\,K. TESS observed TOI-3255 in sectors 11, 38, and 64 and the phase-folded light curve showing a clear transit signal is displayed in Figure~\ref{fig:TESS}. The \textit{TESS} target pixel file (TPF, Figure~\ref{fig:tpf}) shows no evidence of a nearby stellar companion and TOI-3255\,b passes all diagnostic tests run by \textsc{leo-vetter}. Furthermore, the MuSCAT4 observation revealed the transit is achromatic (Figure~\ref{fig:planets}) with the transit depth in each waveband being within 1$\sigma$ of each other ($\delta_{g'}= 9.9_{-0.9}^{+0.9}$\,ppt, $\delta_{r'}= 10.1_{-0.4}^{+0.6}$\,ppt, $\delta_{i'}= 10.9_{-0.4}^{+0.5}$\,ppt, $\delta_{z_s}= 10.4_{-0.4}^{+0.5}$\,ppt). The minor differences can be attributed to differing limb-darkening parameters between the wavebands. We also obtained a high-resolution speckle image of TOI-3255 with Gemini South (Section~\ref{sec:Gemini}), which found no stellar companions within 5-7 magnitudes of the target star and out to 1.2\,$\arcsec$
The result is consistent with our FPP and NFPP from \textsc{triceratops+} (Table~\ref{tab:FPPS}), which assigns a validated planet disposition to TOI-3255\,b and the modified \textsc{RAVEN} pipeline produces high planet probabilities, $>0.99$, compared to all false positive scenarios. The full results of the joint fit can be found in Table~\ref{tab:priors}.

\subsection{Compact Hierarchical Triple Systems}
\label{sec:HTS}

\subsubsection{TOI-4285}

TOI-4285\,b was initially identified by the QLP as a super-Neptune planet candidate, $R_\mathrm{p} = 9.8R_\oplus$, orbiting TOI-4285 ($M_\ast = 1.25M_\odot$, $R_\ast = 1.23R_\odot$, $V=13.5$\,mag, $T_\mathrm{eff} = 6328$\,K; TICv8.2) with a very short period, 1.17\,days. However, our observations find TOI-4285\,b to be a false positive (FP). 

The TESS data in Figure~\ref{fig:TESS} shows a clear apparent transit in sectors 12, 13, 39, 66, and 93, and TOI-4285\,b passes all diagnostic tests run by \textsc{leo-vetter}. However, the ground-based MuSCAT4 data shows the transit is chromatic, with a deeper transit in the $z_s$-band than in the $g'$-band ($\delta_{g'}= 0.4\pm0.1$\,ppt, $\delta_{r'}= 1.5\pm0.1$\,ppt, $\delta_{i'}= 6.2\pm0.4$\,ppt, $\delta_{z_s}= 13.0\pm0.7$\,ppt) (Figure~\ref{fig:planets}). This result leads us to conclude that apparent transit events of TOI-4285\,b are caused by a stellar eclipsing binary. Although we acknowledge this could be due to a background eclipsing binary, following the logic laid out in Section~\ref{sec:BEBexplaination}, we believe TOI-4285 to be a HTS with a compact inner eclipsing binary with period $2.340629\pm0.000002$\,days and a bluer outer third star.

Although the speckle imaging from SOAR (Section~\ref{sec:SOAR}) rules out a companion within 3.5\,magnitudes and 520-2230\,AU of TOI-4285, there are still many configurations of compact HTSs that would fall outside of these limits.

Our conclusion is supported by \textsc{RAVEN}, which produces by far the lowest planet probability when compared with a HTS scenario (Table~\ref{tab:raven}). Furthermore, \textsc{triceratops+} produces an FPP of unity. However, of the 15 scenarios tested by \textsc{triceratops+}, the BEBx2P scenario \citep[An eclipsing binary with twice the reported orbital period around an unresolved background star;][]{Giacalone_triceratops} yields the highest relative probability (1.000). 

\subsubsection{TOI-4873}

TOI-4873\,b was initially identified by both the QLP and SPOC pipelines as a Neptune-sized planet candidate, $R_\mathrm{p} = 6.6R_\oplus$, orbiting TOI-4873 ($M_\ast = 1.1M_\odot$, $R_\ast = 1.1R_\odot)$, $V = 13.3$\,mag, $T_\mathrm{eff} = 5983$\,K; TICv8.2) with a very short period, 0.83\,days. However, our observations find TOI-4873\,b to be a FP. 

The TESS data in Figure~\ref{fig:TESS} shows a shallow apparent transit in sectors 10, 38, and 64, and TOI-4873\,b passes all diagnostic tests run by \textsc{leo-vetter}. However, the ground-based MuSCAT3 data shows the transit is chromatic, with a deeper transit in the $z_s$-band than in the $g'$-band ($\delta_{g'}= 0.0\pm0.0$\,ppt, $\delta_{r'}= 0.6\pm0.3$\,ppt, $\delta_{i'}= 12.4\pm2.5$\,ppt, $\delta_{z_s}= 14.5\pm1.6$\,ppt) (Figure~\ref{fig:planets}). This result leads us to conclude that apparent transit events of TOI-4873\,b are caused by a stellar eclipsing binary. Whilst we acknowledge this could be due to a background eclipsing binary, following the logic laid out in Section~\ref{sec:BEBexplaination}, we believe TOI-4873 to be a HTS with a compact inner eclipsing binary with period $1.6625782\pm0.0000005$\,days and a more blue outer third star. 

Although the speckle imaging from SOAR (Section~\ref{sec:SOAR}) rules out a companion within 4.2\,magnitudes and 380-1640\,AU of TOI-4873, there are still many configurations of compact HTSs that would fall outside of these limits.

Our conclusion is supported by \textsc{RAVEN}, which produces by far the lowest planet probability when compared with a HTS scenario (Table~\ref{tab:raven}). Furthermore, \textsc{triceratops+} produces an FPP of unity. However, of the 15 scenarios tested by \textsc{triceratops+}, the BEBx2P scenario (An eclipsing binary with twice the reported orbital period around an unresolved background star; \citet{Giacalone_triceratops}) yields the highest relative probability (1.000). 

\subsubsection{TOI-5936}

TOI-5936\,b was initially identified by the QLP faint-star search \citep{faintstarsearch} as a super-Neptune planet candidate, $R_\mathrm{p} = 9.1R_\oplus$, orbiting TOI-5936 ($M_\ast = 0.85M_\odot$, $R_\ast = 0.96R_\odot)$, $V = 13.8$\,mag, $T_\mathrm{eff} = 5080$\,K; TICv8.2) with a very short period, 0.378\,days. However, our observations find TOI-5936\,b to be a FP. 

The TESS data in Figure~\ref{fig:TESS} shows a shallow apparent transit in sectors 55 and 82. However, the ground-based MuSCAT4 data (Figure~\ref{fig:planets}) shows a very v-shaped, chromatic eclipse, with a deeper transit in the $z_s$-band than in the $g'$-band. The parameters output from our optimisation are non-physical as the impact parameter and limb-darkening parameters are degenerate with the radius ratio. Therefore, we measure the transit depths from the minimum point in the model and use the optimised white noise parameter for the uncertainties ($\delta_{g'}= 1.2\pm0.4$\,ppt, $\delta_{r'}= 1.3\pm0.2$\,ppt, $\delta_{i'}= 5.3\pm0.2$\,ppt, $\delta_{z_s}= 8.7\pm0.3$\,ppt). 

This result leads us to conclude that apparent transit events of TOI-5936\,b are caused by a diluted stellar eclipsing binary. Whilst we acknowledge this could be due to a BEB, following the logic laid out in Section~\ref{sec:BEBexplaination}, we believe TOI-5936 to be a HTS with a compact inner eclipsing binary with a period of $0.7561400\pm0.0000001$\,days and a more blue outer third star. 

Our conclusion is supported by \textsc{RAVEN}, which produces by far the lowest planet probability when compared with a HTS scenario (Table~\ref{tab:raven}). Furthermore, \textsc{triceratops+} produces an FPP of unity. However, of the 15 scenarios tested by \textsc{triceratops+}, the BEBx2P scenario (An eclipsing binary with twice the reported orbital period around an unresolved background star; \citet{Giacalone_triceratops}) yields the highest relative probability (0.900).

\subsubsection{TOI-6447}
\label{sec:6447}

TOI-6447\,b was initially identified by the QLP faint-star search as a super-Neptune planet candidate, $R_\mathrm{p} = 9.5R_\oplus$, orbiting TOI-6447 ($M_\ast = 1.22M_\odot$, $R_\ast = 0.97R_\odot)$, $V = 13.9$\,mag, $T_\mathrm{eff} = 6256$\,K; TICv8.2) with a very short period, 0.665\,days. Then, using \textsc{leo-vetter} on all available QLP light curves simultaneously, TOI-6447\,b failed several FA and FP diagnostic tests. Notably, TOI-6447\,b showed evidence of the transit events occurring on a significant secondary target. Our observations agree with this diagnostic, finding TOI-6447\,b to be a compact HTS, where the eclipsing binary is off-target on and is resolved from the tertiary component by \textit{Gaia} and MuSCAT3.

The TESS data in Figure~\ref{fig:TESS} shows a clear apparent transit in sectors 61, 88 and 99. However, the ground-based MuSCAT3 data (Figure~\ref{fig:planets}) managed to resolved a nearby eclipsing binary. Using a 1.6\,$\arcsec$ aperture around TOI-6447 the observation shows a flat line in all wavebands. Yet, using a 1.0\,$\arcsec$aperture around TIC 347442933, separated by 3.7\,$\arcsec$ from TOI-6447, shows a very deep, chromatic, v-shaped eclipse. Due to scintillation, a smaller aperture could not be used to fully exclude flux from TOI-6447 in the observation of TIC 347442933. This explains the chromaticity of the nearby binary eclipse, as TOI-6447 is diluting the flux. The chromaticity is such that the eclipse is deeper in the $z_s$-band than the $g'$band ($\delta_{g'}= 43.0\pm2.1$\,ppt, $\delta_{r'}= 80.8\pm0.8$\,ppt, $\delta_{i'}= 115.7\pm0.7$\,ppt, $\delta_{z_s}= 127.9\pm1.0$\,ppt), suggesting that there is more dilution at blue wavelengths. 

\textsc{triceratops+} found an NEB with period $0.6643\pm0.0002$\,days to be the most probable scenario ($0.987$, $68\%$CI: ($0.987, 0.989$)), however, we performed the MCMC fit with the TESS data for the even and odd eclipses separately and found significant odd-even depth differences ($\delta_\mathrm{odd}= 13.6\pm0.4$\,ppt, $\delta_\mathrm{even}= 7.2\pm0.3$\,ppt), although this was not flagged in the dvr. Therefore, there is strong evidence to suggest that TOI-6447 is the bluer outer tertiary star in a HTS with a compact inner eclipsing binary with a period of $1.3286959\pm0.0000009$\,days.

Since TIC 347442933 is resolved from TOI-6447 by \textit{Gaia}, \textsc{RAVEN} would classify this as an NEB. However, our modified version of \textsc{RAVEN} cannot check for an NEB scenario and still requires NEB checks from ground-based observations. 

The bound scenario is supported by information from \textit{Gaia} DR3. The targets' parallaxes are statistically compatible ($1.360\pm0.017$\,mas, $1.375\pm0.105$\,mas) and although the targets have statistically different proper motions (the sky projected relative proper motion is $0.58\pm0.09$\,AU/yr), they are both small ($0.0753$\,AU/yr, $0.0537$\,AU/yr), which may be consistent with Keplerian motion.

\subsubsection{TOI-6747}

TOI-6747\,b was initially identified by the QLP as a Neptune-sized planet candidate, $R_\mathrm{p} = 5.5R_\oplus$, orbiting TOI-6747 ($M_\ast = 1.1M_\odot$, $R_\ast = 1.2R_\odot)$, $V= 12.8$\,mag, $T_\mathrm{eff} = 5875$\,K; TICv8.2) with a very short period, 0.703\,days. Then, using \textsc{leo-vetter} on all available QLP light curves flagged TOI-6747\,b as an FA due to significant changes in the signal-to-noise ratio of the light curve between transits. However, our observations find TOI-6747\,b to be an astrophysical FP. 

The TESS data in Figure~\ref{fig:TESS} shows a shallow, flat-bottomed apparent transit in sectors 12, 13, 39, 66,  93, and 100. The ground-based MuSCAT4 data (Figure~\ref{fig:planets}) detects a very tentative transit, particularly in the $g'$- and $r'$- bands. Due to the low signal-to-noise ratio of the ground-based transit the per band depth differences are insignificant to the $1\sigma$-level, however, over the range of the $g'$-band and $z_s$-band the depth difference is significant to $\sim5\sigma$ ($\delta_{g'}= 1.0\pm0.3$\,ppt, $\delta_{r'}= 0.5\pm0.3$\,ppt, $\delta_{i'}= 2.2\pm0.3$\,ppt, $\delta_{z_s}= 3.0\pm0.3$\,ppt). Furthermore, both \textsc{RAVEN} and \textsc{triceratops+} find TOI-6747\,b to be a FP. \textsc{RAVEN} produces the lowest planet probability when compared with a HTS scenario (Table~\ref{tab:raven}) and \textsc{triceratops+} splits the highest relative probability between the BEBx2P ($0.468$, $68\%$CI: ($0.386, 0.549$))and HTS ($0.313$, $68\%$CI: ($0.252, 0.375$)). These results leads us to conclude that apparent transit events of TOI-6747\,b are not caused by a planet. The deeper eclipse in the $z_s$-band and the \textsc{RAVEN} results lead us to conclude that the signal is generated by an eclipsing binary, heavily diluted by a more blue star. Whilst we acknowledge this could be due to a BEB following the logic laid out in Section~\ref{sec:BEBexplaination}, we believe TOI-6747 to be a HTS with a compact inner eclipsing binary with period $1.405183\pm0.000001$\,days and a bluer outer third star. 

Although the speckle imaging from Gemini South (Section~\ref{sec:Gemini}) rules out a companion within 4-6\,magnitudes and 9.5-567\,AU of TOI-6747, there are still many configurations of compact HTSs that would fall outside of these limits.

\subsubsection{TOI-6775}

TOI-6775\,b was initially identified by the QLP faint-star search as a Neptune-sized planet candidate, $R_\mathrm{p} = 7.9R_\oplus$, orbiting TOI-6775 ($M_\ast = 1.0M_\odot$, $R_\ast = 1.2R_\odot)$, $V = 14.2$\,mag, $T_\mathrm{eff} = 5663$\,K; TICv8.2) with a very short period, 0.594\,days. Then, using \textsc{leo-vetter} on all available QLP light curves, TOI-6775\,b failed an FA test due to significant changes in the signal-to-noise ratio of the light curve between transit events and failed an FP test due to significant differences in the depths of odd and even transits. Our observations agree with the false positive finding and find TOI-6775\,b to be a astrophysical FP. 

The TESS data in Figure~\ref{fig:TESS} shows a shallow apparent transit in sectors 27, 67, and 94. However, the ground-based MuSCAT4 data (Figure~\ref{fig:planets}) shows the apparent transit is chromatic, with a deeper transit in the redder wavebands and no visible transit in the $g'$-band. The parameters output from our optimisation are non-physical as the impact parameter and limb-darkening parameters are degenerate with the radius ratio. Therefore, we measure the transit depths from the minimum point in the model and use the optimised white noise parameter for the uncertainties ($\delta_{g'}= 0.4\pm0.2$\,ppt, $\delta_{r'}= 2.7\pm0.2$\,ppt, $\delta_{i'}= 6.5\pm0.2$\,ppt, $\delta_{z_s}= 9.0\pm0.2$\,ppt).

This result leads us to conclude that apparent transit events of TOI-6775\,b are caused by a stellar eclipsing binary. Whilst we acknowledge this could be due to a BEB, following the logic laid out in Section~\ref{sec:BEBexplaination}, we believe TOI-6775 to be a HTS with a compact inner eclipsing binary with period $1.1867484\pm0.0000004$ days and a more blue outer third star. 

Our conclusion is supported by \textsc{RAVEN}, which produces by far the lowest planet probability when compared with a HTS scenario (Table~\ref{tab:raven}).

Although the speckle imaging from Gemini South (Section~\ref{sec:Gemini}) rules out a companion within 4-6\,magnitudes and 14.8-888\,AU of TOI-6775, there are still many configurations of compact HTSs that would fall outside of these limits.

\subsubsection{TOI-7295}
\label{sec:7295}

TOI-7295\,b was initially identified by the QLP faint-star search as a hot-Neptune planet candidate, $R_\mathrm{p} = 7.5R_\oplus$, orbiting TOI-7295 ($M_\ast = 1.22M_\odot$, $R_\ast = 1.21R_\odot)$, $V = 13.5$\,mag, $T_\mathrm{eff} = 6269$\,K; TICv8.2) with a very short period, 0.773\,days. However, our observations find TOI-7295\,b to be a FP. 

The TESS data in Figure~\ref{fig:TESS} shows an apparent flat-bottomed transit in sectors 14, 15, 41, 55, and 82, and TOI-7295\,b passes all diagnostic tests run by \textsc{leo-vetter}. However, the ground-based MuSCAT3 data (Figure~\ref{fig:planets}) managed to resolved a nearby eclipsing binary. Using 3.2\,$\arcsec$ aperture around TOI-7295 the observation shows the transit is chromatic, with a deeper transit in the $z_s$-band than in the $g'$-band ($\delta_{g'}= 0.06\pm0.00$\,ppt, $\delta_{r'}= 0.89\pm0.00$\,ppt, $\delta_{i'}= 3.35\pm0.11$\,ppt, $\delta_{z_s}= 8.90\pm0.18$\,ppt) (Figure~\ref{fig:planets}). However, this aperture could not exclude all the flux from nearby star TIC 296550897, separated by 4\,$\arcsec$ from TOI-7295, which explains the shallower, diluted eclipse in the redder wavebands. Using a 1.6\,$\arcsec$ aperture around the TIC 296550897, which fully excludes flux from TOI-7295, shows a very deep, chromatic, v-shaped eclipse ($\delta_{g'}= 365.7\pm8.2$\,ppt, $\delta_{r'}= 510.2\pm5.6$\,ppt, $\delta_{i'}= 247.7\pm4.6$\,ppt, $\delta_{z_s}= 289.5\pm2.8$\,ppt). The chromaticity with a deeper eclipse in the $g'$-band than the $z_s$-band is indicative of an eclipsing binary without contamination.

Therefore, there is strong evidence to suggest that TOI-7295 is the bluer outer tertiary star in a HTS with a compact inner eclipsing binary with a period of $1.545809\pm0.000002$\,days. \textsc{RAVEN} does not validate TOI-7295, due to the low planet probability compared to the HEB scenario. Because TIC 296550897 is resolved from TOI-7295 in \textit{Gaia} DR3, we would expect \textsc{RAVEN} to find the lowest probability for an NEB scenario, however, our modified version of \textsc{RAVEN} cannot check for an NEB scenario and therefore still requires NEB checks from ground-based observations. 

The bound scenario is supported by information from \textit{Gaia} DR3. The targets' parallaxes are statistically compatible ($1.428\pm0.013$\,mas, $1.414\pm0.036$\,mas) and although the targets have statistically different proper motions (the sky projected relative proper motion is $0.911\pm0.025$\,AU/yr), they are both small ($0.0196$\,AU/yr, $0.0243$\,AU/yr), which may be consistent with Keplerian motion.

\subsection{Inconclusive}

\subsubsection{TOI-1966}

TOI-1966\,b was initially identified by the QLP as a hot-Neptune planet candidate, $R_\mathrm{p} = 6.3R_\oplus$, orbiting TOI-1966 ($M_\ast = 1.37M_\odot$, $R_\ast = 2.31R_\odot$, $V=9.47$\,mag, $T_\mathrm{eff} = 6592$\,K; TICv8.2 \citealt{paegert2021}) with a very short period, 0.62\,days. However, our observations show chromaticity. 

After the removal of stellar variation via a GP model (Figure~\ref{fig:GP}), the TESS data in Figure~\ref{fig:TESS} shows a shallow apparent transit in sectors 11, 38, and 64. However, the ground-based MuSCAT4 data is flat, with an extremely shallow transit in the $z_s$-band ($\delta_{g'}= 0.00\pm0.09$\,ppt, $\delta_{r'}= 0.19\pm0.08$\,ppt, $\delta_{i'}= 0.53\pm0.09$\,ppt, $\delta_{z_s}= 0.60\pm0.07$\,ppt) (Figure~\ref{fig:planets}). Whist this result suggests that the apparent transit events of TOI-1966\,b are caused by a stellar eclipsing binary, the MuSCAT4 observation suffers from poor detrending in the $g'$-band and the bright magnitude and shallow transit are at the limit of the instrument's observational capabilities. 

Speckle imaging from SOAR (Section~\ref{sec:SOAR}) rules out a companion within 5.5\,magnitudes and 170-740\,AU of TOI-1966, but there are still many false positive configurations that would fall outside of these limits.

Although the observations are inconclusive, \textsc{RAVEN} produces extremely low planet probabilities when compared with the HTS and HTP scenarios (Table~\ref{tab:raven}). Furthermore, \textsc{triceratops+} produces an FPP of unity. We acknowledge this could be due to a background eclipsing binary, but following the logic laid out in Section~\ref{sec:BEBexplaination}, TOI-1966 is more likely to be a HTS with a compact inner eclipsing binary with period $1.2454474\pm0.0000007$\,days and a bluer outer third star. \textsc{triceratops+} finds a significantly high probability for a HTS ($0.896$, $68\%$CI: ($0.862, 0.930$)). It's also possible that TOI-1966 is a HTP consisting of a short-period (0.6227237\,days) circumprimary planet and a bluer outer secondary star on an extremely long orbit. \textsc{triceratops+} also finds a relatively higher probability for a HTP ($0.011$, $68\%$CI: ($0.009, 0.014$)) and we cannot rule out the HTP scenario with such a weak transit detection in the ground-based observations.

Radial velocity follow-up may be able to detangle the nature of TOI-1966\,b.

\subsubsection{TOI-5011}

TOI-5011\,b was initially identified by the QLP as a Neptune-sized planet candidate, $R_\mathrm{p} = 6.7R_\oplus$, orbiting TOI-5011 ($M_\ast = 0.7M_\odot$, $R_\ast = 0.8R_\odot)$, $V = 14.7$\,mag, $T_\mathrm{eff} = 4471$\,K; TICv8.2 \citealt{paegert2021}) with a short period, 2.606\,days. However, our observations of TOI-5011\,b show a possible hint of chromaticity.

The TESS data in Figure~\ref{fig:TESS} shows a flat-bottomed transit in sectors 11, 38, 65, 66, and 93, and TOI-5011\,b passes all diagnostic tests run by \textsc{leo-vetter}. However, the ground-based MuSCAT4 data (Figure~\ref{fig:planets}) shows an ingress that appears to be significantly shallower in the $g'$-band. The fitted depths are $\delta_{g'}= 1.9\pm1.4$\,ppt, $\delta_{r'}= 5.2\pm0.6$\,ppt, $\delta_{i'}= 6.9\pm1.0$\,ppt, $\delta_{z_s}= 4.2\pm0.7$\,ppt, but the lack of in-transit data points reduces the reliability of this result.

\textsc{RAVEN} vets this target ($>0.9$) but does not validate it ($<0.99$) with the failing FP scenario being the HTS scenario (Table~\ref{tab:raven}). Furthermore, \textsc{triceratops+} produces an FPP of 0.09, which is insufficient to validate the candidate but places it in the "possible planet" category. Given the ambiguity of the results, we leave TOI-5011 as inconclusive. 

\section{Discussion}
\label{sec:Discussion}

\subsection{TOI-3255 b}

TOI-3255\,b displays achromatic transits in our ground-based observations and no nearby contaminants. Therefore, we validate TOI-3255\,b as a planet with radius $7.74^{+2.19}_{-1.67}R_\oplus$ and period $2.245822\pm{0.000001} $\,days orbiting a K-dwarf star. This places TOI-3255\,b in the Neptunian desert regime, where very few planets have been confirmed. Although, a large fraction of confirmed desert planets are hosted by K-dwarfs, $\sim32\%$, even though observational biases have historically under-represented K-dwarf hosts \citep{refId0}. Using mass-radius relations of \citet{Chen_2017} as done in \citet{Kempton_2018}, we compute a predicted mass of $58^{+10}_{-11}$\,M$_\oplus$. We recommend this target for radial velocity follow-up to confirm the planetary nature and provide a mass measurement. Based on our computed mass and the stellar properties we predict a semi-amplitude of $\sim 32$\,m/s. Spectroscopic observations would also allow an isochronal age to be determined, which would be particularly interesting given the planet's position in the Neptunian desert. Formation mechanisms for Neptunian desert planets are largely uncertain \citep{Owen2018, HEM} and fully characterising TOI-3255\,b would add it to the growing sample of planets used to investigate the unusual formation and evolution pathways governing the Neptunian desert.

\subsection{Vetting Pipelines}

Applying \textsc{leo-vetter} to all available QLP light curves for each target, successfully rejects five of our targets and vets TOI-3255\,b as a promising planet candidate. There are however four targets that are vetted as planet candidates but observations find them to be FPs and two targets identified as FAs which observations find to be astrophysical FPs. 

Both \textsc{RAVEN} and \textsc{triceratops+} confirm the validation of TOI-3255\,b as a planet candidate in the Neptunian desert parameter space. The injection-recovery method of \textsc{RAVEN} achieves this using only TESS photometry, whereas the probabilistic vetting approach of \textsc{triceratops+} benefits from additional multi-wavelength observations and in some case contrast curves. This demonstrates that minimal observational resources are needed for robust validation of candidates in the desert; just \textit{TESS} photometry and a single ground-based observation to rule out the NSFP scenario. 

Regarding specifying the most probable FP scenario, \textsc{RAVEN} and \textsc{triceratops+} often disagree. Looking at the prior probabilities of both pipelines, the overall trend of \textsc{triceratops+} preferring BEB scenarios whilst \textsc{RAVEN} favours HEB scenarios is expected, although the source of this discrepancy in the priors merits further investigation. An estimation of realistic background probabilities using the \textit{Gaia} archive is much closer to the background probability used by \textit{RAVEN} than \textit{triceratops+}, giving us more confidence in the results from \textit{RAVEN}.

We confirm the nature of the FP scenario for six candidates by the chromatic depth variations of observed eclipses. Specifically, we see deeper eclipses at bluer wavelengths. This is inconsistent with most EB scenarios and would require a precisely aligned configuration of angular separation and photometric dilution to be a BEB. Instead, it is best explained by a redder EB, diluted by a bluer, long-period, tertiary companion. This is consistent with HTSs, known to be common in applicable configurations.

Despite the pipeline not being designed for QLP light curves, \textsc{RAVEN} successfully assigned the same disposition as we find from our observational results for the majority of targets in our sample. In this study, the pipeline has never assigned an incorrect disposition; targets are either given the same disposition as observations or remain inconclusive/candidates. This verifies the reliability and robustness of \textsc{RAVEN}.

\subsection{Implications on the Neptunian Desert}

Eight of our ten candidates are confirmed FPs. Among these, HTSs appear to dominate. This is consistent with our expectations from stellar multiplicity statistics \citep{Czavalinga2023}. The typical periods and dilution fractions of HTSs \citep{He2023} mean that even a modest HTS occurrence rate can dominate the Neptunian desert parameter space more so than other areas of parameter space. \citet{Barrientosinprep} conducted a study of TESS candidates in the Neptunian desert with $R_\mathrm{p} < 8R_\oplus$ and with FGK-type host stars, whereby they used \textsc{triceratops} to validate 20 new Neptunian Desert exoplanets. During their search, they found $\sim40\%$ of their sample to have FPP$>70\%$. These thorough analyses are important to avoid misclassifying FPs as planets, as was the case for K2-399\,b \citep{K2-399}. If FPs are wrongly confirmed as planets occurrence rate estimates for the Neptunian desert will be biased and the boundaries may be affected. Inaccurate occurrence rates and boundaries may lead to misinterpretation of the physical origins of the desert and the planet formation and migration mechanisms that generate desert dwelling planets. 

Chromaticity allows us to distinguish between planets and FPs in cases where radial velocity measurements would not. Expanding this work to assess the type of FPs amongst their sample would be the next step to progress our broader understanding of multi-stellar systems. In order to distinguish HTSs and BEBS from EBs, this study shows that multi-wavelength photometry is effective. We also show that to properly distinguish between BEBs and HTSs, automated validation pipelines must use realistic prior probabilities to remove systematic misclassification of HTSs as BEBs, particularly when being used on Neptunian desert candidates. 

\subsection{Galactic Kinematic Analysis}
The formation conditions of planetary systems changed throughout the history of the Milky Way. The environment in which planets and stars form can impact their composition, the system’s architecture and occurrence rates \citep{Nielsen_Planet_Formation_2023,Johnson_Giant_Occurrence_Metallicity_2010,Hallatt_thickdisk_planets_2025}. Trends between planets and their host star's composition were studied for rocky planets \citep[e.g.][]{Adibekyan_compositional_link_2021} and gas giants \citep[e.g.][]{Thorngren_mass_metallicity_giants_2016}. \citet{Hallatt_thickdisk_planets_2025} studied the impact of formation conditions on the occurrence of planets predicting that giant planets should be even less abundant than rocky planets resulting in a higher rocky-to-giant planet ratio around thick disk stars. As the sample for Neptunian planets is sparse, such trends have not been studied in detail for the Neptunian desert. However, \citep{Hallatt2025} find host star metallicities to be reflective of close-in gas giant host stars and the galactic kinematics to suggest an older population of host stars. The formation conditions can also have implications on the composition of these systems. To fully explore this a larger sample of planets spanning the thick and thin disk needs to be studied.

Furthermore, the binary fraction is suggested to vary with age of the stellar population with it being lower for older stars \citep{Hwang2021}. As binary systems evolve with age and close binaries harden, i.e. reducing the separation between the two stars, and wide binaries to soften, eventually becoming unbound \citep{Marks2011, Leigh2015}. 

\begin{figure}
    \centering
    \includegraphics[width=0.9\linewidth]{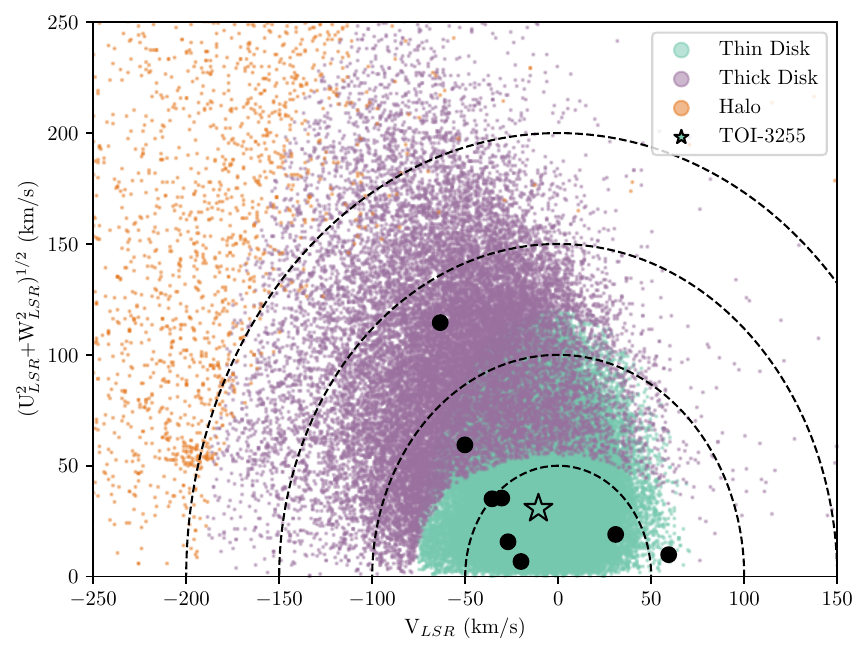}
    \caption{Toomre diagram. Our targets are shown in black with the validated planet TOI-3255 highlighted as a star. The APOGEE sample colour-coded by its kinematic galactic memberships is shown in the background.}
    \label{fig:toomre}
\end{figure}

These formation conditions are imprinted onto the systems in their chemistry and kinematics. Determining the galactic membership of systems hence enables demographic studies across the galaxy providing insights into the formation and evolution.
We hence compute the galactic kinematics of the systems described in \citet{Johnson_Soderblom_galactic_space_velocity_1987}. We follow \citet{Bensby_lsr_2003} using the stellar properties reported in \textit{Gaia} DR3 \citep{Gaia_DR3_Release_Summary_2023}, the Local Standards of Rest from \citet{Koval_lsr_2009,Schoenrich_lsr_2010,Coskunoglu_RAVE_LSR_2011,Bobylev_LSR_2014,Francis_LSR_2014,Tian_Stellar_Kinematic_LAMOST_LSR_2015} and \citet{Almeida_Fernandes_Stellar_Ages_LSR_2018} and velocity dispersion and fractional populations from \citet{Bensby_lsr_2014} and \citet{Chen_PAST_I_2021}. Finally, we weight the resulting probabilities. We show these systems on a Toomre diagram in \autoref{fig:toomre} with the galactic memberships computed for the APOGEE \citep{Niveder_APOGEE_Data_Reduction_2015,Majewski_APOGEE_Overview_2017,Abdurrouf_APOGEE_DR17_Release_2022} sample as done in \citet{Eschen_TOI4311_2026} using the LSRs from \citet{Almeida_Fernandes_Stellar_Ages_LSR_2018} and velocity dispersions from \citet{Chen_PAST_I_2021} in the background. We highlight the validated planet TOI-3255\,b with a star. TOI-3255\,b lies in the thin disk of the Milky Way with a kinematic probability of 96\%. As expected the majority of our targets lie within the thin disk of the Milky Way. However, TOI-6447 has a kinematic probability of $\sim$70\% of lying in the thick disk and TOI-6775 is to 50\% in the thin and 50\% in the thick disk.

\section{Conclusions}

We have validated the planet candidate TOI-3255\,b through multi-wavelength observations, finding a planet radius $7.74^{+2.19}_{-1.67}R_\oplus$ and period $2.245822\pm{0.000001} $\,days. This places TOI-3255\,b in the Neptunian desert regime, where very few planets have been confirmed and the formation mechanisms shaping the region are still up for debate \citep{Owen2018, HEM}. Radial velocity follow-up of this target would confirm the planet and provide a mass measurement, which would add it to the growing sample of Neptunian desert planets used to investigate their unusual formation and evolution pathways.

We also confirm 8 false positives amongst the Neptunian desert planet candidates. Multi-wavelength observations reveal that many of our desert candidates exhibit chromaticity indicative of hierarchical triple systems rather than background eclipsing binaries, with eclipses appearing deeper in bluer wavelengths. This is evidence that hierarchical triple systems are a dominant source of false positives in the Neptunian desert, although a larger, unbiased sample would help to confirm this trend. Nevertheless, thorough treatment of hierarchical triple systems is essential for reliable validation of planet candidates and accurate analyses of the Neptunian desert population.

We have also independently confirmed the accuracy of \textsc{RAVEN}, which produces results consistent wour observational results. Future ground-based follow-up efforts of Neptunian desert planet candidates will benefit from improved injection-recovery-based  validation pipelines like \textsc{RAVEN} and multi-wavelength photometric observations. These intermediate steps will allow radial velocity programs to focus resources on validated planet candidates to confirm them and gain mass measurements. 
 
\section{Acknowledgments}

This paper is based on observations made with the MuSCAT instruments, developed by the Astrobiology Center (ABC) in Japan, the University of Tokyo, and Las Cumbres Observatory (LCOGT). MuSCAT3 was developed with financial support by JSPS KAKENHI (JP18H05439) and JST PRESTO (JPMJPR1775), and is located at the Faulkes Telescope North on Maui, HI (USA), operated by LCOGT. MuSCAT4 was developed with financial support provided by the Heising-Simons Foundation (grant 2022-3611), JST grant number JPMJCR1761, and the ABC in Japan, and is located at the Faulkes Telescope South at Siding Spring Observatory (Australia), operated by LCOGT. This work is part funded by UKRI grant EP/X027562/1. We acknowledge the use of public TESS data from pipelines at the TESS Science Office and at the TESS Science Processing Operations Center. This paper includes data collected by the TESS mission that are publicly available from the Mikulski Archive for Space Telescopes (MAST). Funding for the TESS mission is provided by NASA's Science Mission Directorate. This research has made use of the Exoplanet Follow-up Observation Program website, which is operated by the California Institute of Technology, under contract with the National Aeronautics and Space Administration under the Exoplanet Exploration Program. Funding for KB was provided by the European Union (ERC AdG SUBSTELLAR, GA 101054354). This work is partly supported by JSPS KAKENHI Grant Numbers JP24H00017, JP24K00689, JP25K24620, JP26H01402, and JP26K00755.

\section{Data Availability}

The TESS data are available from MAST, at \url{https://mast.stsci.edu/portal/Mashup/Clients/Mast/Portal.html}. The multi-wavelength photometry from LCOGT and the speckle imaging from SOAR and Gemini are available for public download from the ExoFOP-TESS archive at \url{https://exofop.ipac.caltech.edu/tess/target.php?id=295541511}. \textsc{exoplanet}, \textsc{leo-vetter}, \textsc{triceratops+}, and \textsc{RAVEN} are available on github.



\bibliographystyle{mnras}
\bibliography{main} 


\appendix
\clearpage
\onecolumn

\begin{landscape}
\section{Additional Sample Information}

\subsection{Candidate Parameters}

\begin{table}
\caption{Stellar and planet parameters of the sample candidates prior to failing vetting and validation.}
    {\centering
    \resizebox{682pt}{!}{%
    \begin{tabular}[h]{lccccccccc}
    Parameter* & TOI-1966 & TOI-4285 & TOI-4873 & TOI-5011 & TOI-5936 & TOI-6447 & TOI-6747 & TOI-6775 & TOI-7295\\
    \hline\\
    {\textbf{Identifiers}}\\
    TIC ID & 242120884 & 310105752 & 228694725 & 418298773 & 396378209 & 347442932 & 343717397 & 100263315 & 99796664\\
    RA (J2000) & 13:59:55.81 & 16:43:33.78 & 12:56:06.53 & 13:09:26.82 & 20:56:57.68 & 08:53:01.23 & 18:12:07.04 & 20:26:00.26 & 20:40:53.84\\
    Dec. (J2000) & -43:19:38.34 & -75:59:18.29 & -26:12:15.27 & -81:57:46.64 & +03:59:49.26 & -13:03:02.52 & -72:52:38.45 & -48:55:13.51 & +29:56:24.56\\
    {\textbf{Astrometric Parameters}*} &\\
    Parallax (mas) & $3.73\pm0.04$ & $1.34\pm0.01$ & $1.86\pm0.02$ & $3.43\pm0.01$ & $2.49\pm0.02$ & $1.36\pm0.02$ & $2.09\pm0.01$ & $1.25\pm0.02$ & $1.43\pm0.01$\\
    Distance (pc) & $254_{-3}^{+3}$ & $745_{-7}^{+6}$ & $548_{-20}^{+98}$ & $289_{-1}^{+1}$ & $412_{-12}^{32}$ & $703_{-8}^{+8}$ & $473_{-3}^{+3}$ & $740_{-40}^{+26}$ & $697_{-7}^{+8}$\\
    {\textbf{Stellar Parameters**}}\\
    Mass (M$_\odot$) &
$1.4\pm0.2$ & $1.3\pm0.2$ & $1.1\pm0.2$ & $0.91\pm0.04$ & $0.73\pm0.2$ & $1.10\pm0.04$ & $0.94\pm0.04$ & $0.96\pm0.06$ & $1.04\pm0.04$ \\
    Radius (R$_\odot$) &
$2.3\pm0.1$ & $1.23\pm0.05$ & $1.10\pm0.06$ & $0.789\pm0.004$ & $0.99\pm0.09$ & $1.03\pm0.01$ & $1.315\pm0.009$ & $1.2\pm0.1$ & $1.24\pm0.01$ \\
    T$_\text{eff}$ (K)*** & $6592\pm136$ & $6328\pm129$ & $5983\pm132$ & $4471\pm122$ & $5080\pm122$ & $6258\pm122$ & $5875\pm130$ & $5663\pm122$ & $6269\pm122$\\
    \textit{TESS}-mag & $9.049\pm0.006$ & $12.953\pm0.006$ & $12.612\pm0.008$ & $13.496\pm0.006$ & $13.034\pm0.008$ & $13.346\pm0.007$ & $12.257\pm0.006$ & $13.490\pm0.006$ & $13.04pm0.03$\\
    V-mag & $9.474\pm0.003$ & $13.5\pm0.1$ & $13.4\pm0.1$ & $14.7\pm0.5$ & $13.82\pm0.09$ & $13.9\pm0.1$ & $12.84\pm0.07$ & $14.2\pm0.2$ & $13.54\pm0.08$ \\
    {\textbf{Candidate Parameters***}} &\\
    Period (days) &
$0.622724$ & $1.170315$ & $0.831292$ & $2.606056$ & $0.378070$ & $0.664348$ & $0.702591$ & $0.593374$ & $0.772904$ \\
 &
$\pm0.0000003$ & $\pm0.000002$ & $\pm0.0000003$ & $\pm0.000002$ & $\pm0.0000005$ & $\pm0.0000005$ & $\pm0.0000005$ & $\pm0.0000004$ & $\pm0.000001$ \\
    T0 (BJD-2457000) &
$2334.4755\pm0.0004$ & $3872.9642\pm0.0007$ & $3771.180\pm0.001$ & $3838.1780\pm0.0009$ & $3784.2680\pm0.0009$ & $3124.204\pm0.002$ & $3124.2043\pm0.0007$ & $2035.942\pm0.003$ & $3833.998\pm0.003$ \\
    Depth (ppt) &
$0.63\pm0.03$ & $9.2\pm4.0$ & $6.1\pm3.6$ & $4.7\pm0.5$ & $5.2\pm0.8$ & $15.0\pm0.7$ & $1.9\pm0.2$ & $4.4\pm0.9$ & $3.6\pm0.2$ \\
    Duration (hours) &
$1.31\pm0.03$ & $1.37\pm0.05$ & $1.33\pm0.07$ & $1.75\pm0.06$ & $0.97\pm0.05$ & $1.56\pm0.04$ & $0.98\pm0.06$ & $1.53\pm0.11$ & $1.54\pm0.13$ \\
    \hline
    \end{tabular}}
    \par}
    \raggedright
    \footnotesize{* Astrometric parameters are taken from \textit{Gaia} Data Release 3 \citep[DR3;]{Gaia_DR3_Release_Summary_2023}}\\
    \footnotesize{** Other stellar parameters are taken from TICv8.2 \citep{paegert2021} and ExoFOP (\url{https://exofop.ipac.caltech.edu/tess/target.php?id=295541511}) or, if unavailable, \textit{Gaia} DR3.}\\
    \footnotesize{*** Candidate parameters are from least-squares fits of the \textit{TESS} data only. \textbf{Please note; these parameters assume a planetary transit but these targets are confirmed or suspected false positives.}}\\
    \label{tab:Candidates}
\end{table}

\end{landscape}

\subsection{RUWE numbers}

\begin{table}
\caption{Renormalized Unit Weight Error (RUWE) numbers for our sample.}   
    {\centering
    \begin{tabular}[h]{l|c|c}
    TOI & RUWE* & RUWE (T2**)\\
    \hline
    1966 & 2.25 & -\\
    3255 & 1.08 & -\\
    4285 & 0.98 & -\\
    4873 & 0.96 & -\\
    5011 & 1.01 & -\\
    5936 & 1.40 & -\\
    6447 & 1.02 & 1.07\\
    6747 & 1.00 & -\\
    6775 & 1.20 & -\\
    7295 & 1.04 & 1.02\\
    \hline\\
    \end{tabular}
    \par}
    \footnotesize{*A RUWE of 1.4 is loosely considered the threshold for unproblematic astrometry, with RUWE $>$ 1.4 often being used as an indicator of unresolved binaries\citep{Belokurov, Stassun_2021}.}\\
    \footnotesize{**T2 denotes the nearby eclipsing binaries shown to host the apparent transits instead of TOI-6447 and TOI-7295}
    \label{tab:RUWE}
\end{table}

\clearpage
\onecolumn

\subsection{TESS Target Pixel Files}
\label{sec:tpf}

\begin{figure*}
\centering
\begin{subfigure}[b]{0.3\textwidth}
    \includegraphics[width=\textwidth]{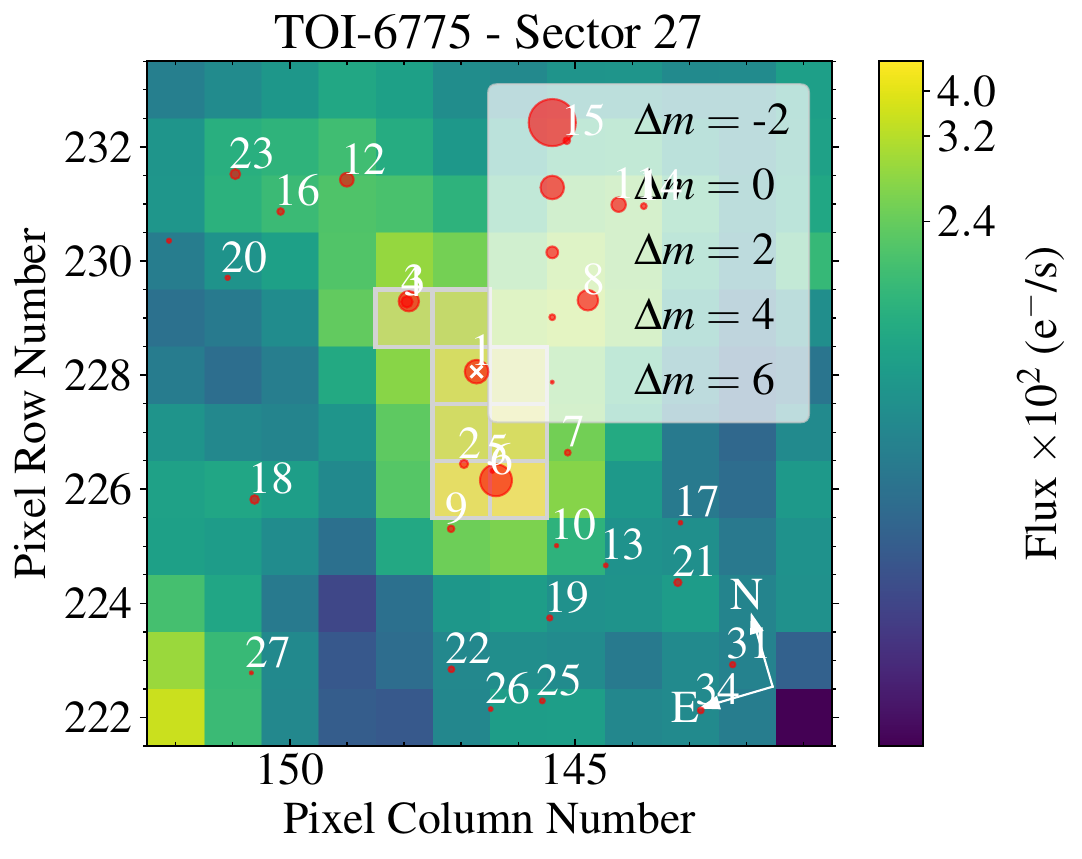}
\end{subfigure}
\hfill
\begin{subfigure}[b]{0.32\textwidth}
    \includegraphics[width=\textwidth]{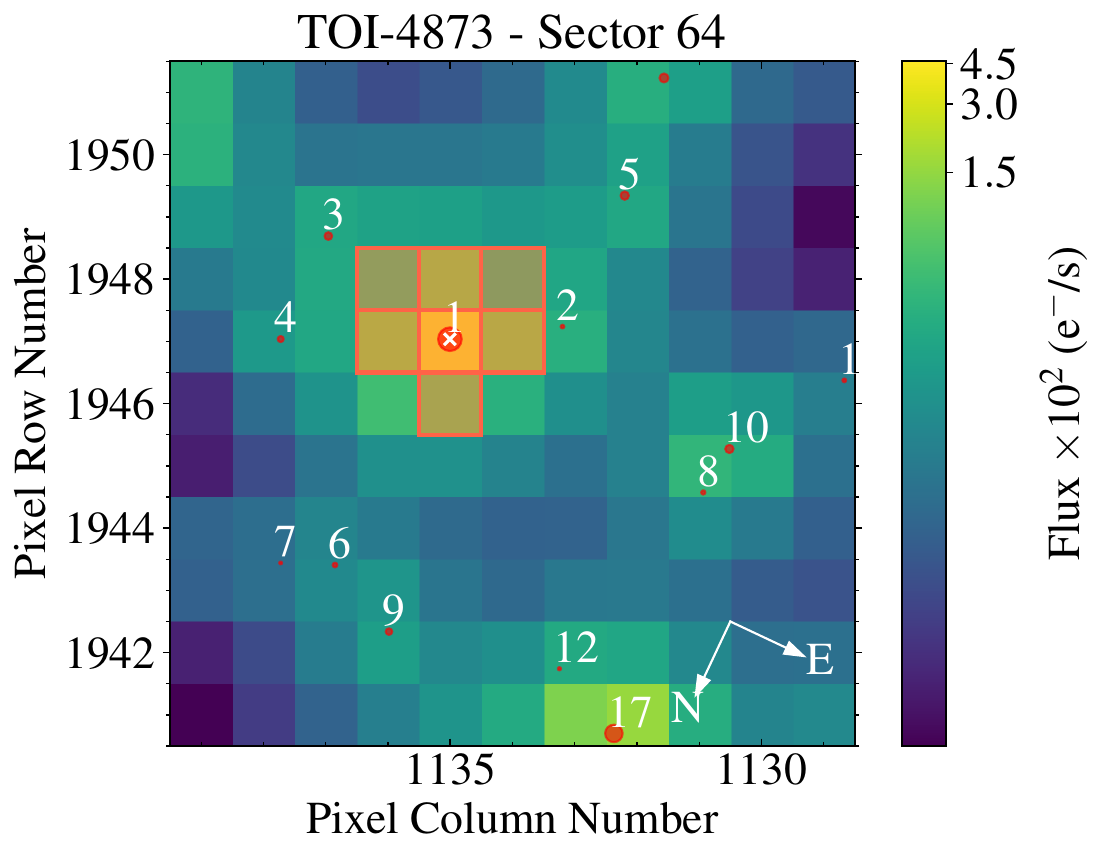}
\end{subfigure}
\hfill
\begin{subfigure}[b]{0.32\textwidth}
    \includegraphics[width=\textwidth]{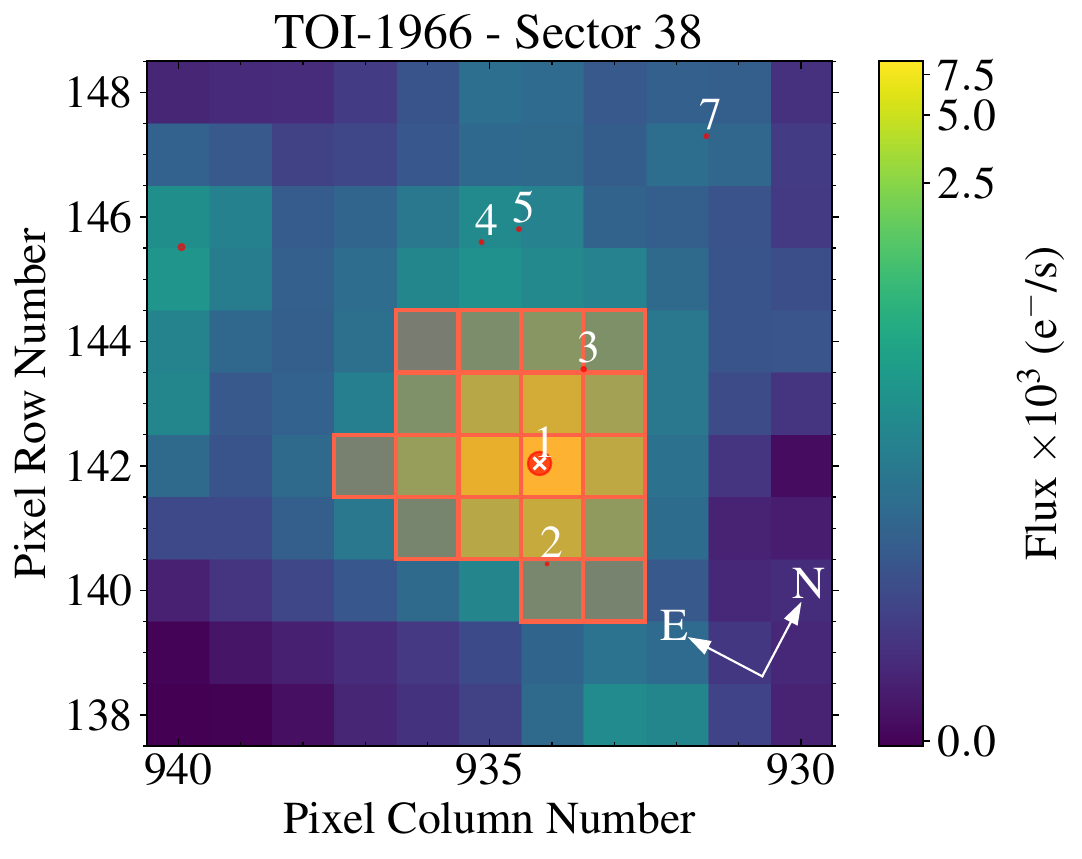}
\end{subfigure}
\hfill
\begin{subfigure}[b]{0.32\textwidth}
    \includegraphics[width=\textwidth]{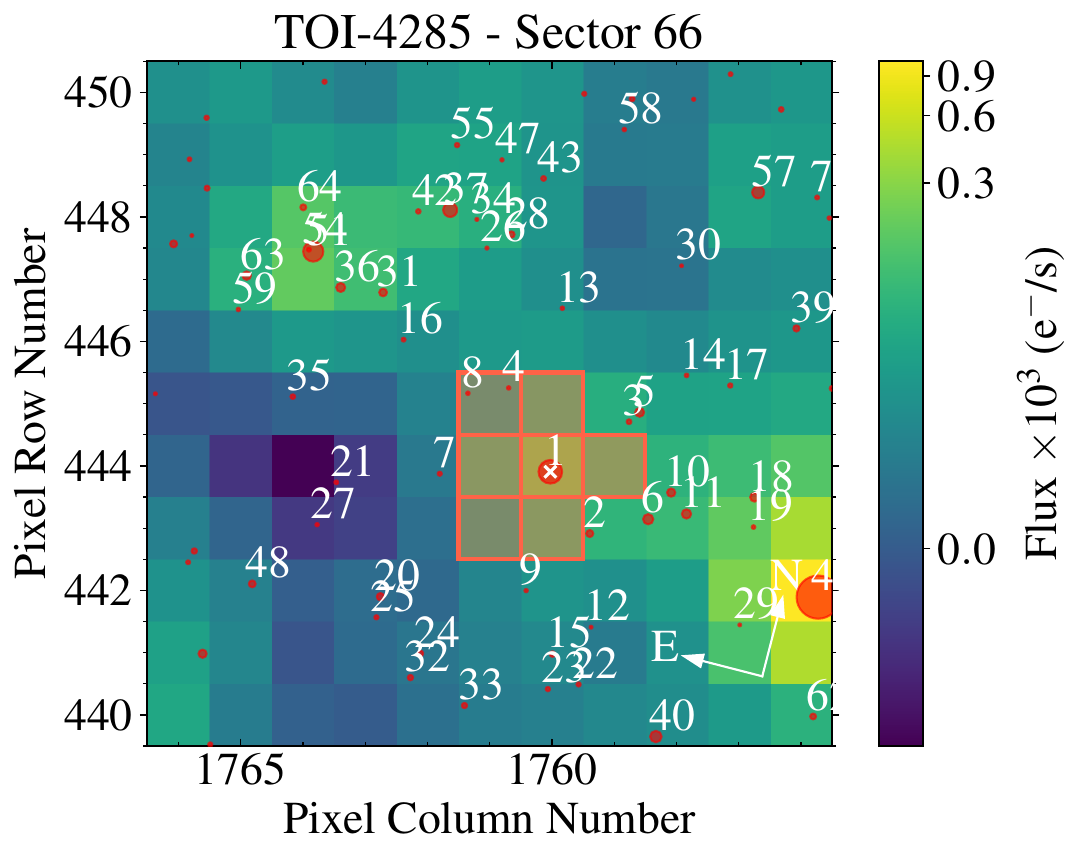}
\end{subfigure}
\hfill
\begin{subfigure}[b]{0.32\textwidth}
    \includegraphics[width=\textwidth]{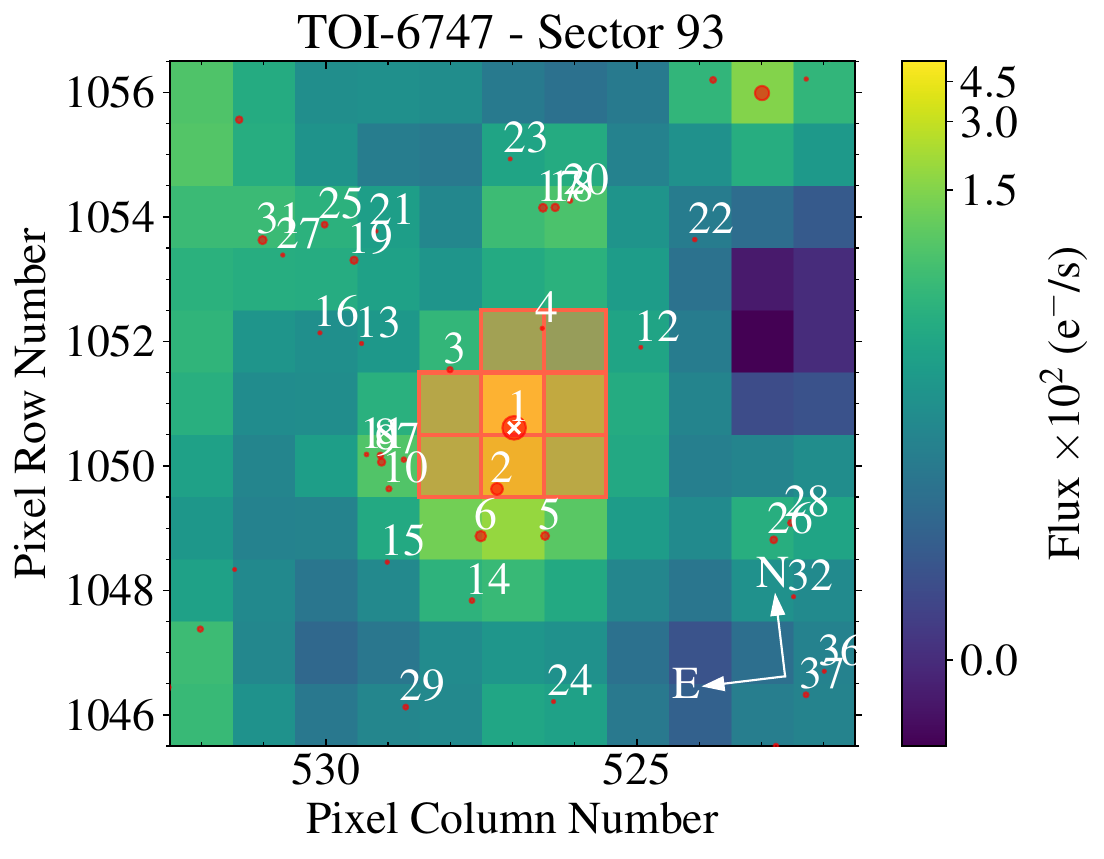}
\end{subfigure}
\hfill
\begin{subfigure}[b]{0.32\textwidth}
    \includegraphics[width=\textwidth]{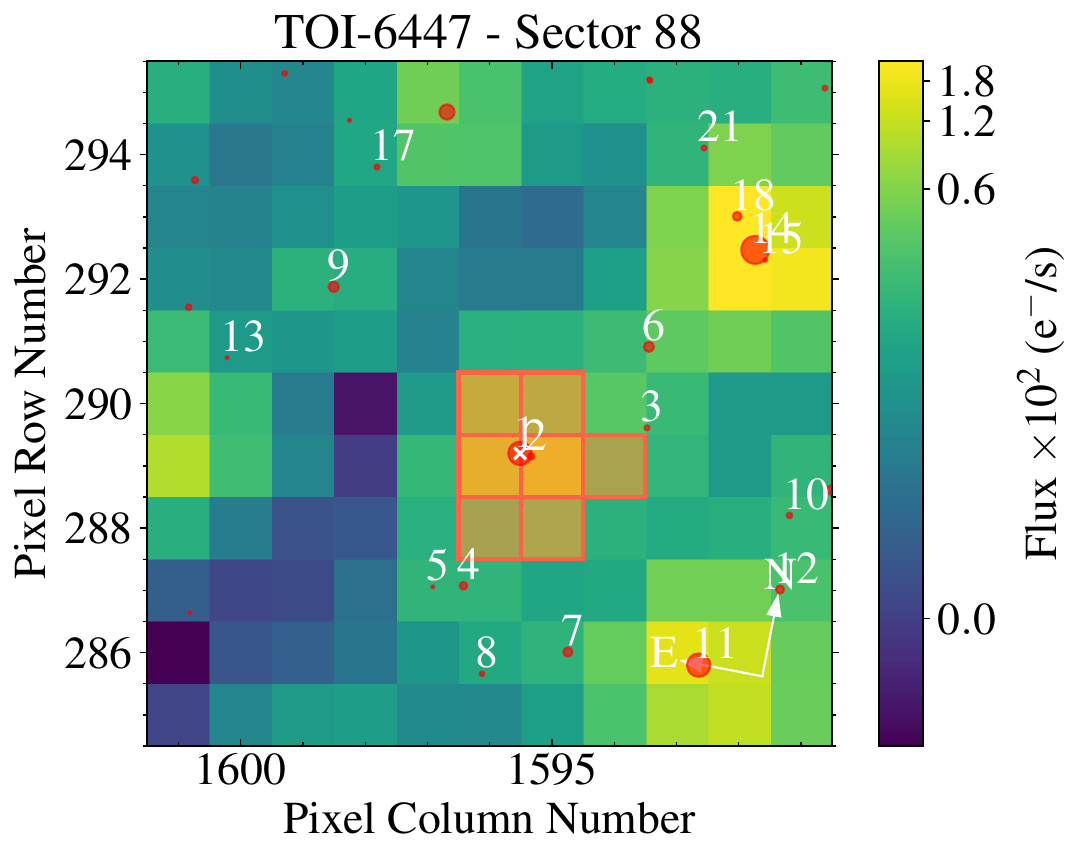}
\end{subfigure}
\hfill
\begin{subfigure}[b]{0.32\textwidth}
    \includegraphics[width=\textwidth]{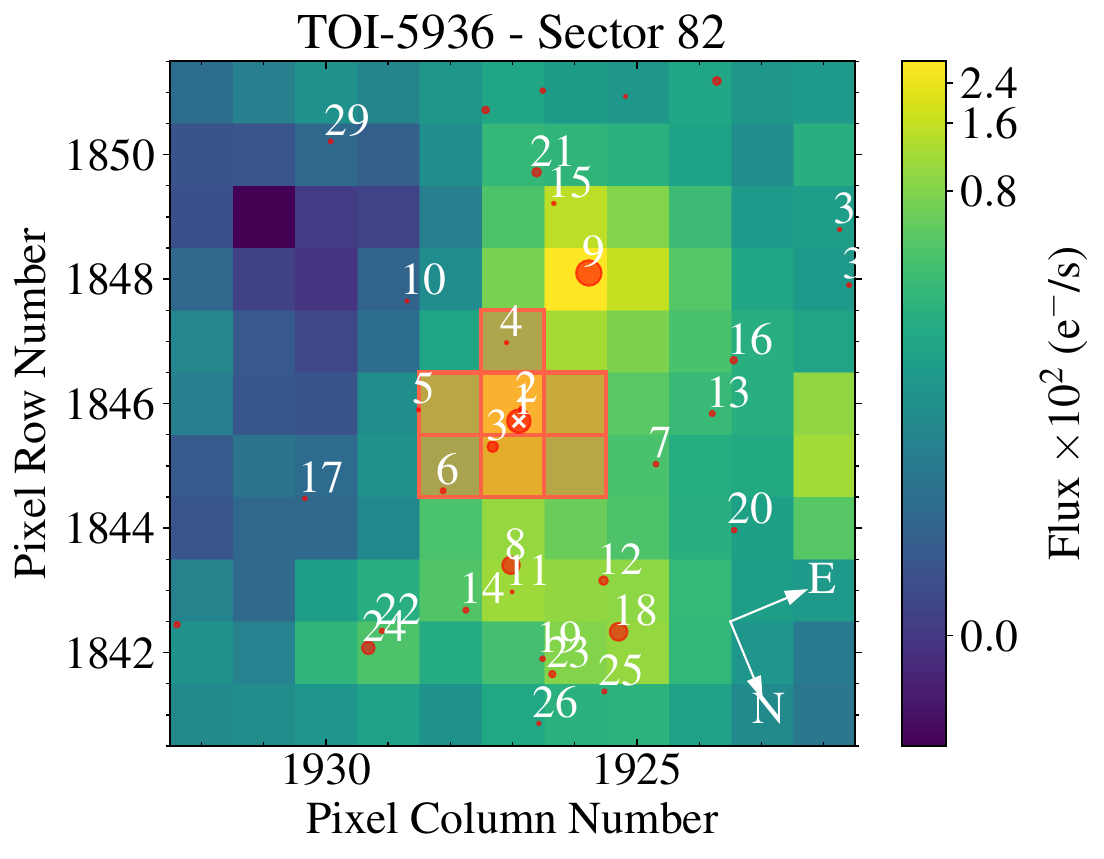}
\end{subfigure}
\hfill
\begin{subfigure}[b]{0.32\textwidth}
    \includegraphics[width=\textwidth]{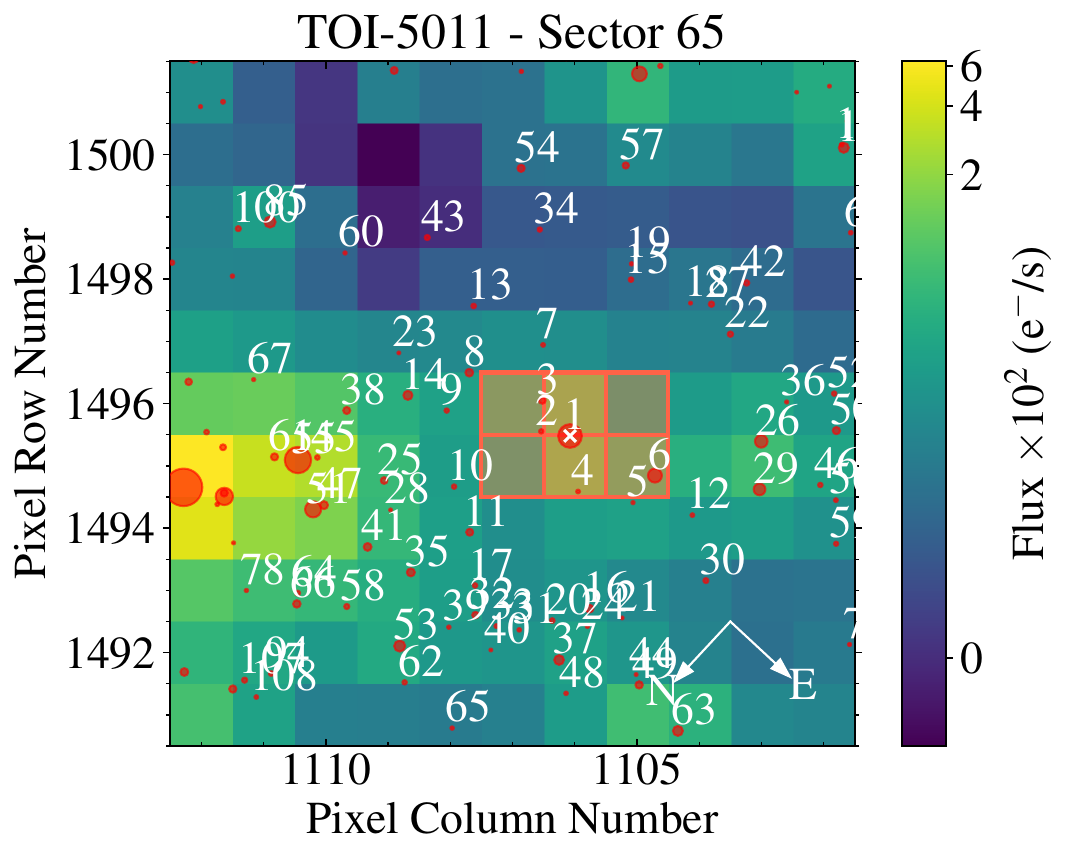}
\end{subfigure}
\hfill
\begin{subfigure}[b]{0.32\textwidth}
    \includegraphics[width=\textwidth]{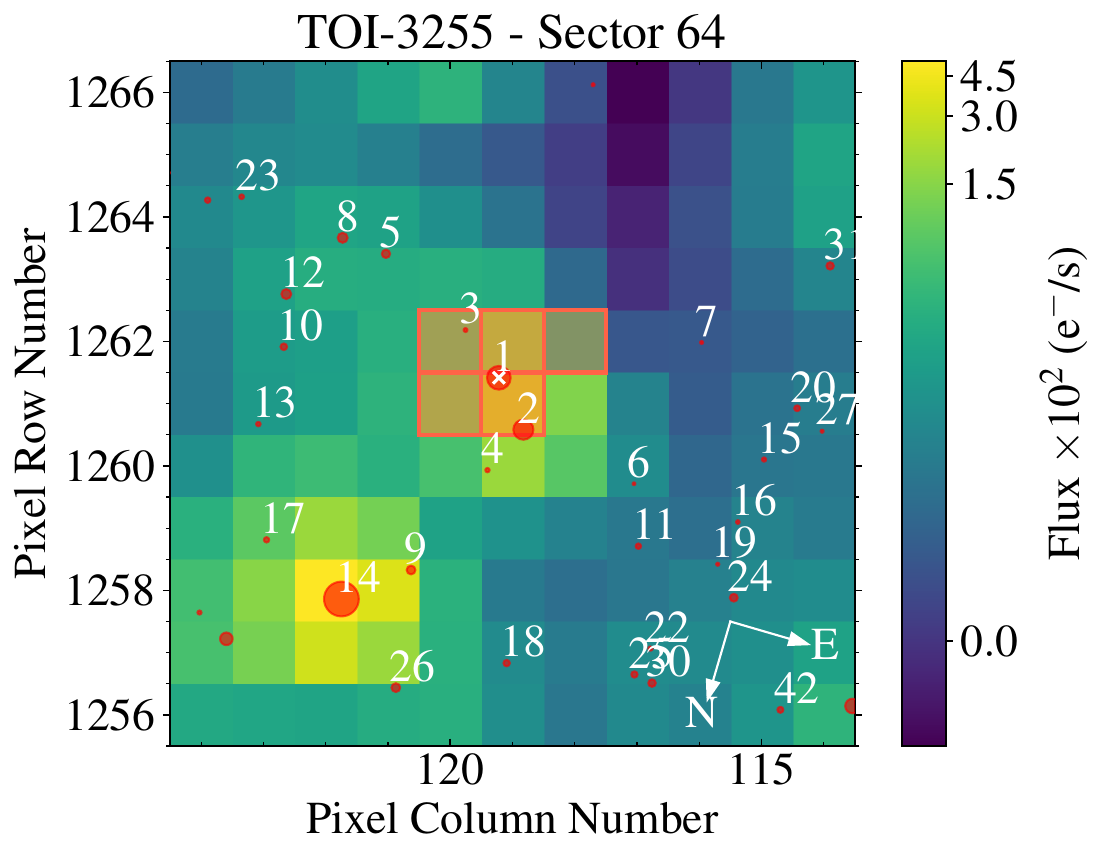}
\end{subfigure}
\hfill
\begin{subfigure}[b]{0.32\textwidth}
    \includegraphics[width=\textwidth]{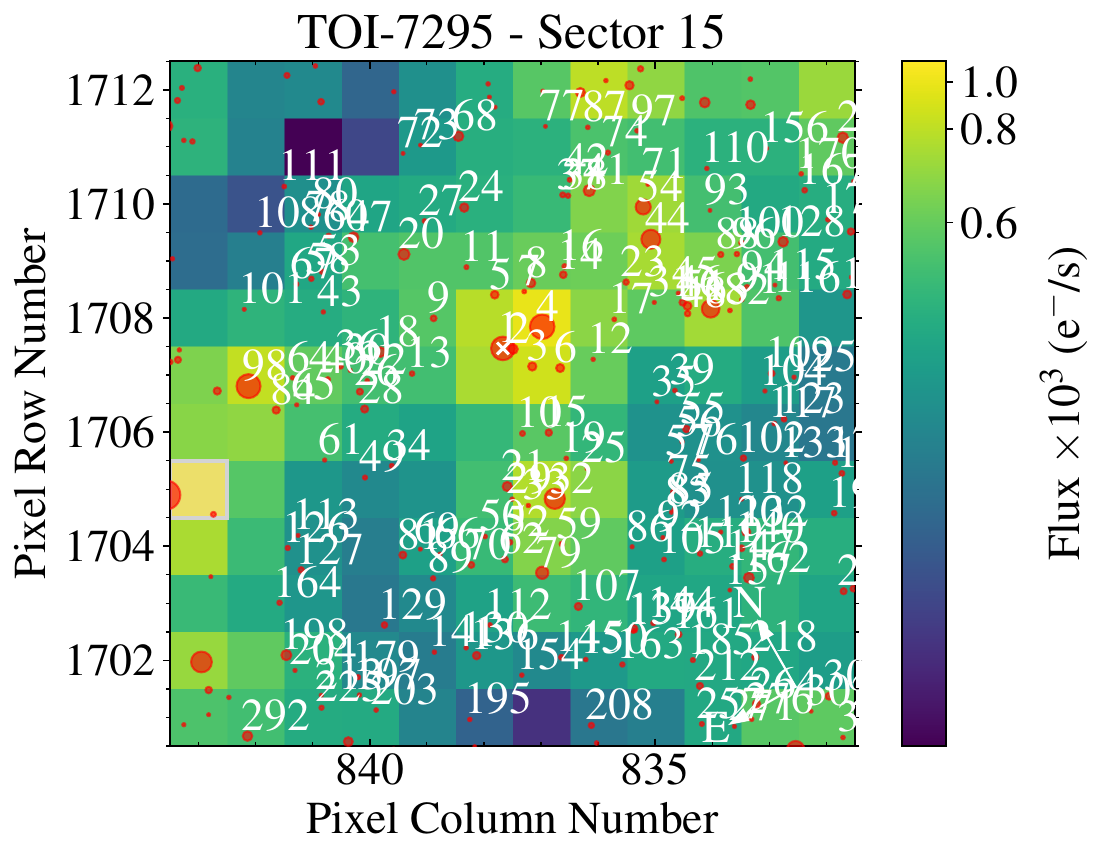}
\end{subfigure}
\caption{The average image across the time series in the Target Pixel File (TPF) for a single \textit{TESS} sector for each target; showing each target (white cross), the aperture mask used by SPOC (red squares), and other nearby \textit{Gaia} DR3 sources (red circles). Created using \textsc{TPFPLOTTER} \citep{Aller2020}}
\label{fig:tpf}
\end{figure*}

\clearpage
\onecolumn

\section{Contrast Curves}

\begin{figure*}
\centering
\begin{subfigure}[b]{0.3\textwidth}
    \includegraphics[width=\textwidth]{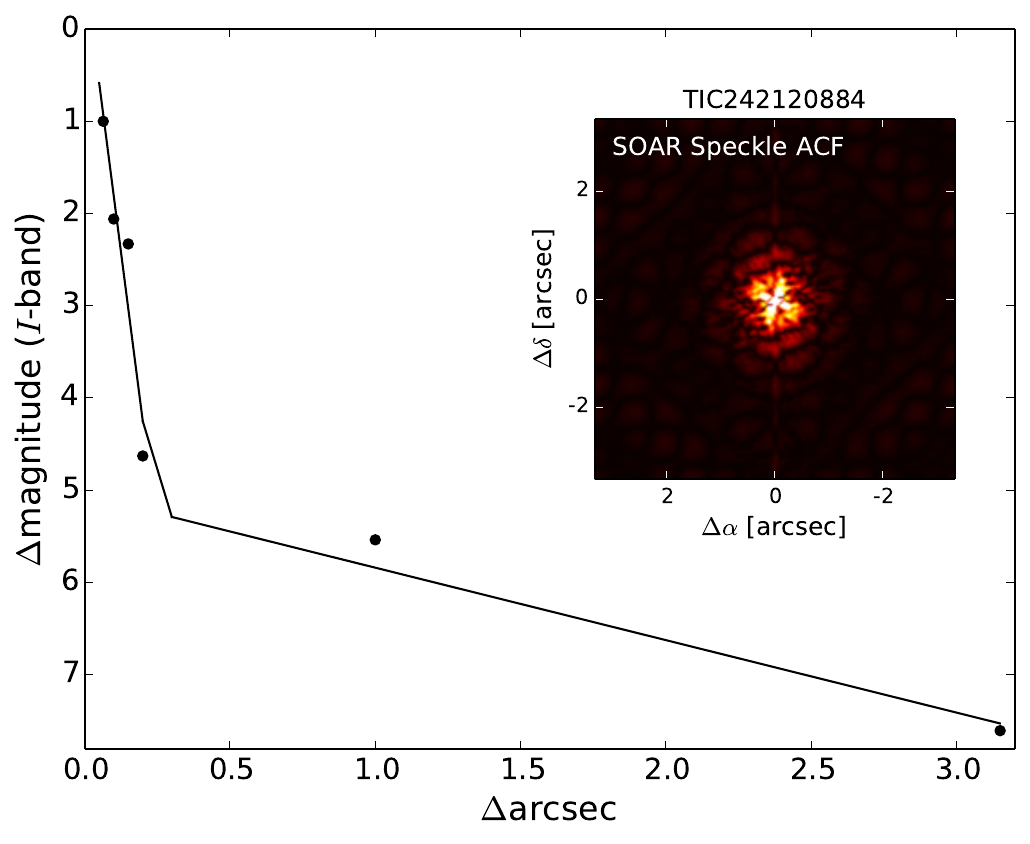}
\end{subfigure}
\hfill
\begin{subfigure}[b]{0.3\textwidth}
    \includegraphics[width=\textwidth]{Images/gemini.pdf}
\end{subfigure}
\hfill
\begin{subfigure}[b]{0.3\textwidth}
    \includegraphics[width=\textwidth]{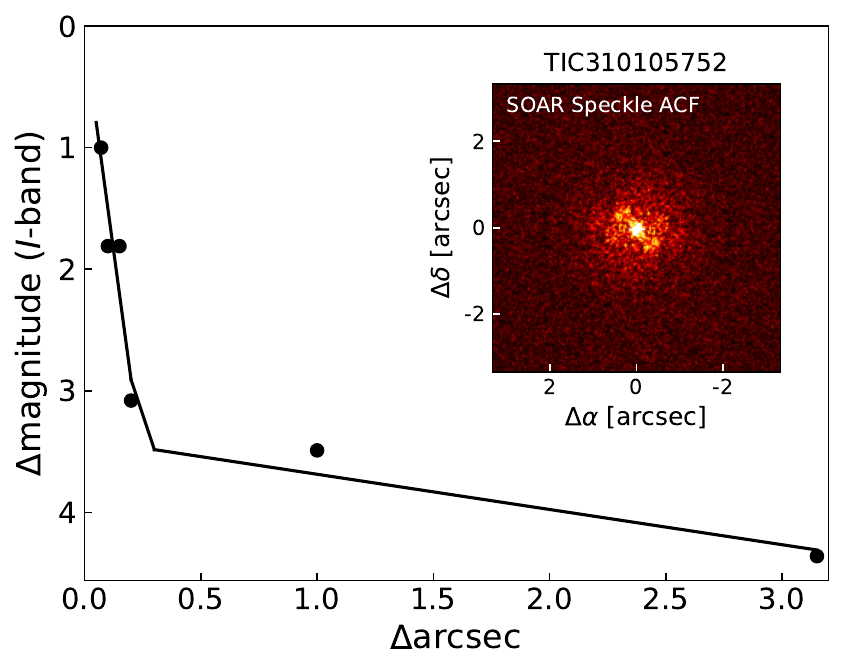}
\end{subfigure}
\hfill
\begin{subfigure}[b]{0.3\textwidth}
    \includegraphics[width=\textwidth]{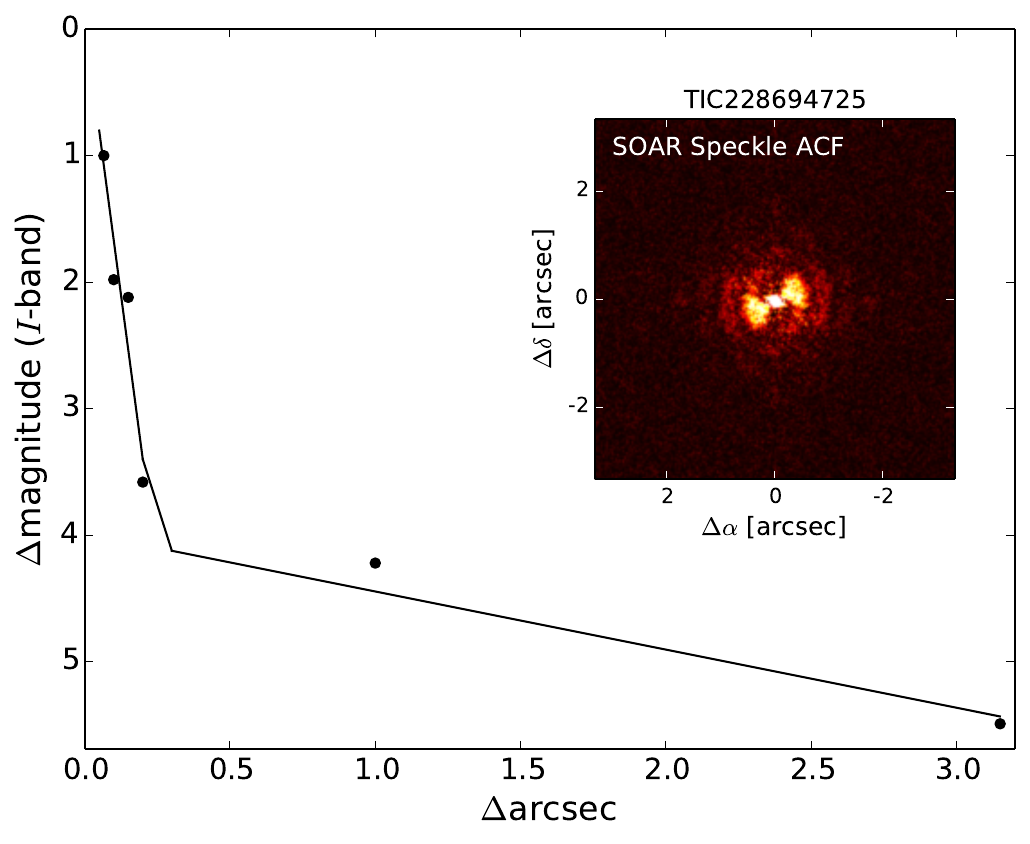}
\end{subfigure}
\hfill
\begin{subfigure}[b]{0.3\textwidth}
    \includegraphics[width=\textwidth]{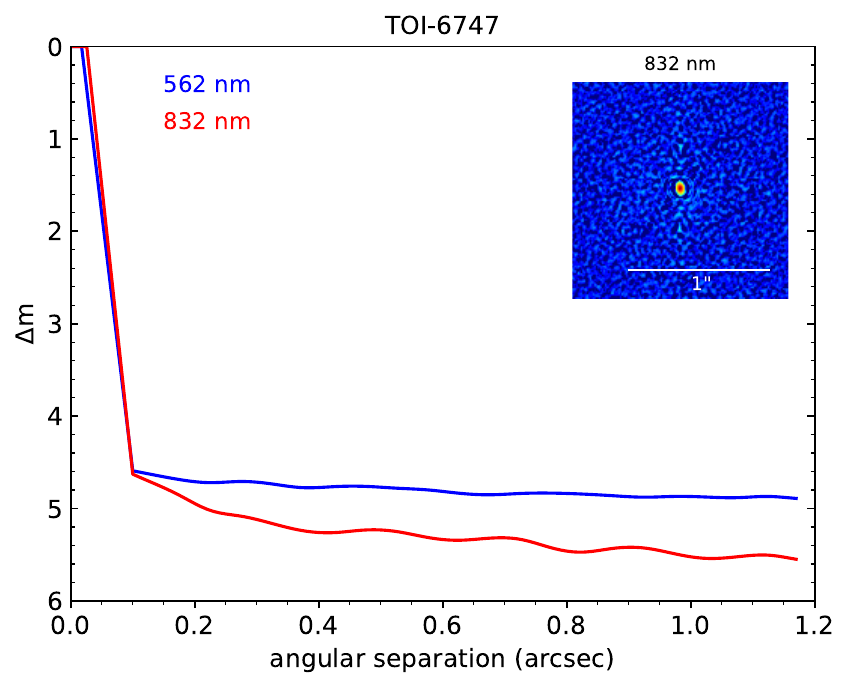}
\end{subfigure}
\hfill
\begin{subfigure}[b]{0.3\textwidth}
    \includegraphics[width=\textwidth]{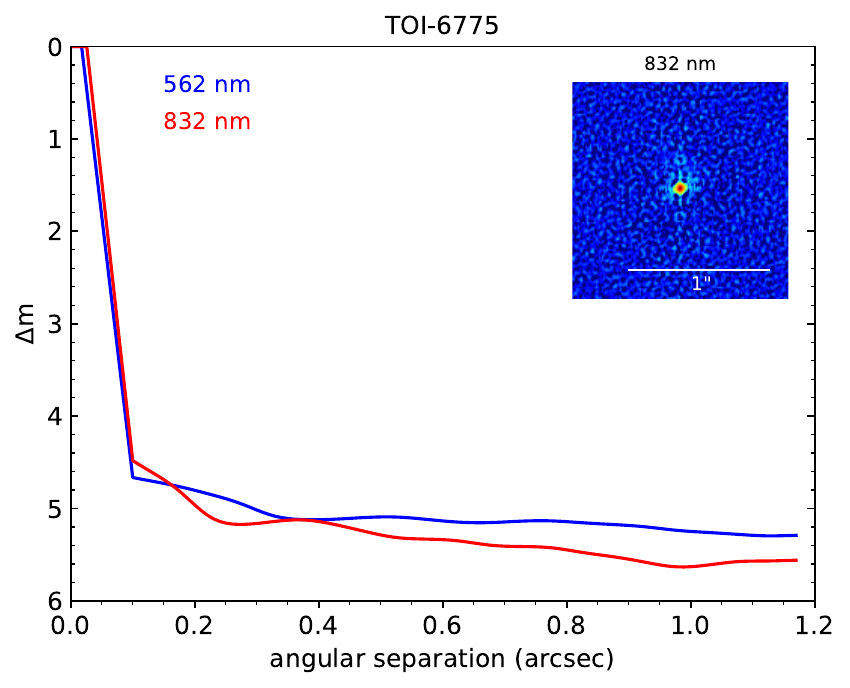}
\end{subfigure}
\caption{Plots showing the $5\sigma$ detection sensitivities and speckle auto-correlation functions (inset) from the observations from Gemini South and SOAR described in Sections~\ref{sec:Gemini} and~\ref{sec:SOAR}. The stars, TOI-1966, TOI-4285, and TOI-4873 were found to have no bright close companions within $3\arcsec$ and TOI-3255, TOI-6747, and TOI-6775 were found to have no bright close companions within $1.2\arcsec$.}
\label{fig:speck}
\end{figure*}

\section{TOI-1966 GP model}

\begin{figure*}
\centering
\includegraphics[width=\linewidth]{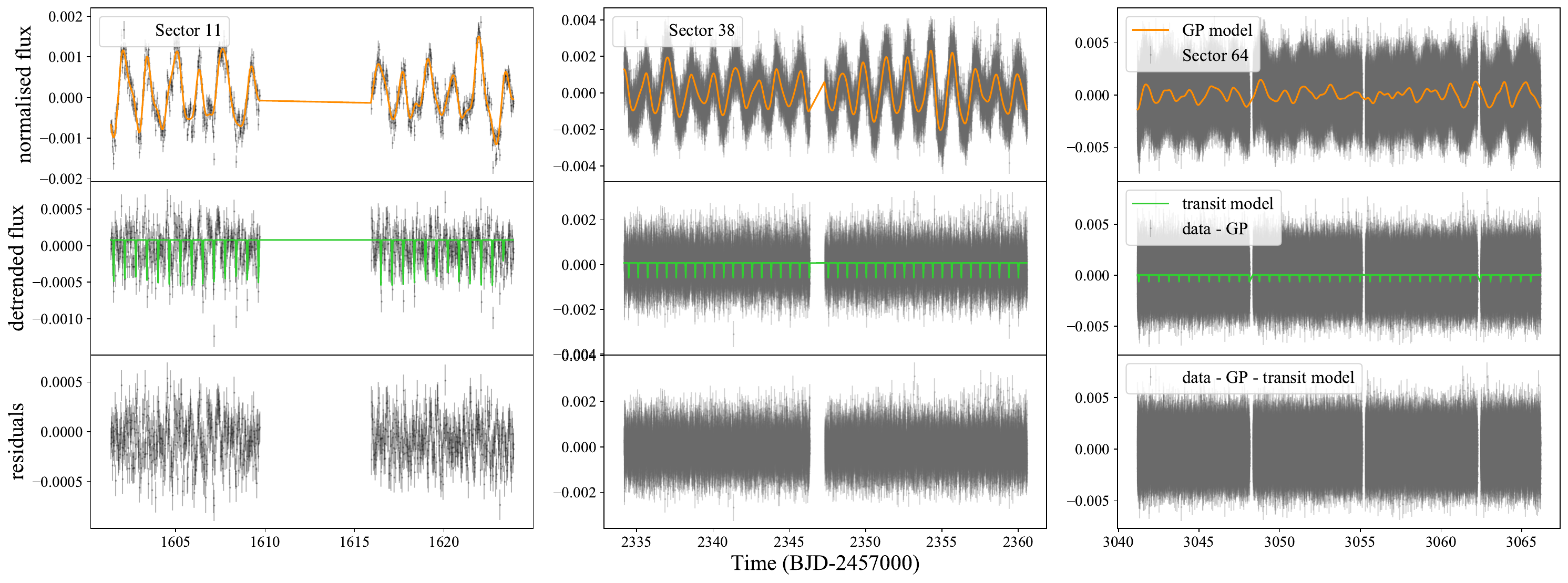}
\caption{Light curves of TOI-1966 from \textit{TESS} sectors 11, 38, and 64 to show the detrending performed on the data before phasefolding and further analyses. The top row of panels shows the raw light curve with the best-fit Gaussian Process (GP) model overplotted (orange line). The middle row shows the residuals of the GP model with the best-fit transit model overplotted (green line). The GP and transit models were generated by \textsc{exoplanet}. The bottom row of panels shows the residuals of both the GP and transit models.}
\label{fig:GP}
\end{figure*}


\bsp	
\label{lastpage}
\end{document}